\pdfoutput=1
\documentclass[floatfix,aps,prl,reprint,groupedaddress]{revtex4-2}

\usepackage{graphicx}% Include figure files
\usepackage{dcolumn}% Align table columns on decimal point
\usepackage{bm}% bold math
\usepackage{braket}
\usepackage{csquotes}
\usepackage{amsmath}
\usepackage{amssymb}
\usepackage[separate-uncertainty=true]{siunitx}
\usepackage[dvipsnames]{xcolor}
\usepackage[normalem]{ulem}
\usepackage[hidelinks]{hyperref}

\begin{document}
%%%%%%%%%%%%%%%%%%%%%%%%%%%%%%%%%%%%%%%%%%%%%%%%%%%%%%%%%%%%%%%%%%%%%%%%%%%%%
%Title
%%%%%%%%%%%%%%%%%%%%%%%%%%%%%%%%%%%%%%%%%%%%%%%%%%%%%%%%%%%%%%%%%%%%%%%%%%%%%
\title{Biexciton binding energies and exciton-exciton interaction strengths in Transition-Metal Dichalcogenide Monolayers}

%%%%%%%%%%%%%%%%%%%%%%%%%%%%%%%%%%%%%%%%%%%%%%%%%%%%%%%%%%%%%%%%%%%%%%%%%%%%%
%Authors
%%%%%%%%%%%%%%%%%%%%%%%%%%%%%%%%%%%%%%%%%%%%%%%%%%%%%%%%%%%%%%%%%%%%%%%%%%%%%
\author{Max Wegerhoff}
\email{Contact author: max.wegerhoff@uni-bonn.de}
\author{Stefan Linden}
\author{Andrea Bergschneider}
\affiliation{Physikalisches Institut, University of Bonn, 53115 Bonn, Germany}

%%%%%%%%%%%%%%%%%%%%%%%%%%%%%%%%%%%%%%%%%%%%%%%%%%%%%%%%%%%%%%%%%%%%%%%%%%%%%
%Abstract
%%%%%%%%%%%%%%%%%%%%%%%%%%%%%%%%%%%%%%%%%%%%%%%%%%%%%%%%%%%%%%%%%%%%%%%%%%%%%
\begin{abstract}
We use femtosecond pump-probe spectroscopy to measure the interaction of excitons in WS$_2$ and MoS$_2$ monolayers via the optical Stark effect. Using cross-circularly polarized pump and probe pulses, we determine the $1s$-$1s$ and $2s$-$1s$ biexciton binding energies. In co-circular configuration, we measure the repulsive $1s$-$1s$ and $2s$-$1s$ interaction strengths.
Together with our previous results, we complete a dataset on biexciton binding energies and exciton-exciton interaction strengths in WSe$_2$, WS$_2$, MoSe$_2$, and MoS$_2$ monolayers, which allows for benchmarking many-body theories and engineering excitonic interactions in van der Waals heterostructures.
\end{abstract}

\maketitle
%%%%%%%%%%%%%%%%%%%%%%%%%%%%%%%%%%%%%%%%%%%%%%%%%%%%%%%%%%%%%%%%%%%%%%%%%%%%%
%Introduction: general
%%%%%%%%%%%%%%%%%%%%%%%%%%%%%%%%%%%%%%%%%%%%%%%%%%%%%%%%%%%%%%%%%%%%%%%%%%%%%
\textit{Introduction.}---
Transition metal dichalcogenide (TMDC) monolayers exhibit reduced dielectric screening, resulting in enhanced Coulomb interactions and the formation of tightly bound excitons \cite{mak_atomically_2010,splendiani_emerging_2010, chernikov_exciton_2014, he_tightly_2014, wang_colloquium_2018}. Due to their valley-selective optical selection rules, excitons can be excited in a single valley using circularly polarized light \cite{cao_valley-selective_2012, mak_control_2012, sallen_robust_2012, zeng_valley_2012}. This valley degree of freedom gives rise to distinct exciton-exciton interactions, as excitons within the same valley interact repulsively, while those in opposite valleys interact attractively and form bound biexciton states \cite{shahnazaryan_exciton-exciton_2017, ye_efficient_2018, barbone_charge-tuneable_2018, li_revealing_2018, gu_enhanced_2021}.
Recently, TMDC monolayers have increasingly been incorporated into van der Waals heterostructures to engineer novel excitonic and many-body phenomena through interlayer coupling, electrical control and moiré potentials \cite{fang_strong_2014, thureja_electrically_2022, liu_optical_2025, mhenni_engineering_2025, huber_optical_2026}. Knowledge of the intrinsic properties of the constituent monolayers is therefore essential for understanding and engineering these complex structures.
Although key excitonic properties, such as the binding energy \cite{zhu_exciton_2015, hanbicki_measurement_2015, hill_observation_2015, liu_exciton-polaron_2021}, Bohr radius \cite{stier_magnetooptics_2018, goryca_revealing_2019, wang_giant_2020-1}, effective mass \cite{stier_magnetooptics_2018, goryca_revealing_2019}, and lifetime \cite{moody_intrinsic_2015, robert_exciton_2016, fang_control_2019}, are now well established for monolayers of the commonly used TMDCs WSe$_2$, WS$_2$, MoSe$_2$, and MoS$_2$, a quantitative determination of biexciton binding energies and exciton–exciton interaction strengths remains incomplete.

The optical Stark effect is a powerful tool for probing excitonic interactions in TMDC monolayers \cite{yong_biexcitonic_2018,cunningham_resonant_2019,slobodeniuk_ultrafast_2023, choi_ultrafast_2024, uto_interaction-induced_2024, evrard_ac_2025, wegerhoff_coherent_2025}. 
It relies on a red-detuned pump field that coherently couples to the excitonic states, inducing an energy shift of the latter, the so-called Stark shift.
For large detunings $\delta$ between the pump and the exciton transition, the Stark effect resembles the behavior of a two-level system familiar from atomic physics and quantum optics. However, as the detuning approaches the exciton binding energy, exciton-exciton interactions start to play a dominant role \cite{zimmermann_dynamical_1988,schmitt-rink_linear_1989,combescot_semiconductors_1992}.
Unlike resonant excitation schemes, which suffer from a rapid population of defect and dark exciton states as well as valley depolarization \cite{glazov_exciton_2014,leisgang_exchange_2024}, the non-resonant pump field induces only a virtual excitation persisting for the Heisenberg time $\tau_\text{virt} \sim \hbar/\delta$. For typical detunings this corresponds to a few tens of femtoseconds, far shorter than the timescales of scattering, dephasing and relaxation processes. The measured Stark shift therefore gives access to the pure exciton-exciton interactions.

%%%%%%%%%%%%%%%%%%%%%%%%%%%%%%%%%%%%%%%%%%%%%%%%%%%%%%%%%%%%%%%%%%%%%%%%%%%%%
%Introduction: Our work
%%%%%%%%%%%%%%%%%%%%%%%%%%%%%%%%%%%%%%%%%%%%%%%%%%%%%%%%%%%%%%%%%%%%%%%%%%%%%
In this Letter, we perform optical Stark shift measurements on h-BN encapsulated and charge-controlled WS$_2$ and MoS$_2$ monolayers. In cross-circular configuration we determine the binding energy of $1s$-$1s$ and $2s$-$1s$ biexcitons. In co-circular configuration we measure the repulsive exciton-exciton interaction and determine the $1s$-$1s$ and $2s$-$1s$ interaction strength.  Using the same methodology as in our previous study on WSe$_2$ and MoSe$_2$ monolayers \cite{wegerhoff_coherent_2025}, we complete a dataset on exciton-exciton interactions in the four archetypal TMDC monolayers WSe$_2$, WS$_2$, MoSe$_2$, and MoS$_2$.

%%%%%%%%%%%%%%%%%%%%%%%%%%%%%%%%%%%%%%%%%%%%%%%%%%%%%%%%%%%%%%%%%%%%%%%%%%%%%
%Sample and setup
%%%%%%%%%%%%%%%%%%%%%%%%%%%%%%%%%%%%%%%%%%%%%%%%%%%%%%%%%%%%%%%%%%%%%%%%%%%%%
\textit{Sample and setup.}---
We perform measurements on WS$_2$ and MoS$_2$ devices sharing the same geometry with the TMDC monolayer encapsulated in h-BN and a gold backgate \cite{wegerhoff_coherent_2025} (see the Supplemental Material (SM) following the references for further details). The backgate is used to compensate unintentional doping and tune the monolayer to charge neutrality, where all pump-probe measurements are performed. Charge neutrality is identified from gate-dependent reflectance measurements, using the $2s$ exciton as a sensitive probe of free carriers (see the SM).\label{txt:cnp} At charge neutrality, the absorption of the $1s$ and $2s$ exciton states results in  simple Lorentzian dips in the reflection spectra. The linewidths of the $1s$ and $2s$ transitions are both approximately $\SI{6}{\milli\electronvolt}$ in WS$_2$, while they are $\SI{7}{\milli\electronvolt}$ and $\SI{9}{\milli\electronvolt}$, respectively, in MoS$_2$.

The measurements of optical Stark shift are carried out in a time-resolved pump-probe scheme at cryogenic temperature ($T \approx \SI{15}{\kelvin}$, see the SM for further details). The pump pulse is always red-detuned by $\delta_{1s}$ relative to the corresponding $1s$ exciton transition. As a result, no real excitation of excitons can take place. Instead the pump field induces a polarization in the semiconductor material that leads to an instantaneous energy shift $\Delta_\lambda$ of the exciton states $\lambda = 1s, 2s, \dots$, which is then measured by the probe pulse. In the low intensity regime the Stark shift $\Delta_\lambda$ depends linearly on the intensity of the pump. Therefore we always measure $\Delta_\lambda$ for multiple different peak intensities $I_\text{pk}$, such that the normalized Stark shift $\Delta_\lambda / I_\text{pk}$ can be determined from a linear fit. In practice, we limit the maximum Stark shift to $\SI{1}{\milli\electronvolt}$ and adjust the peak intensity accordingly within a range of $\SI{1}{\mega\watt\per\centi\meter\squared}$ to $\SI{300}{\mega\watt\per\centi\meter\squared}$.
As the Stark shift depends on the instantaneous pump intensity at the position of the monolayer, we use a larger pump spot and longer pump pulse compared to the probe pulse in order to reduce averaging effects.

\begin{figure}
\includegraphics{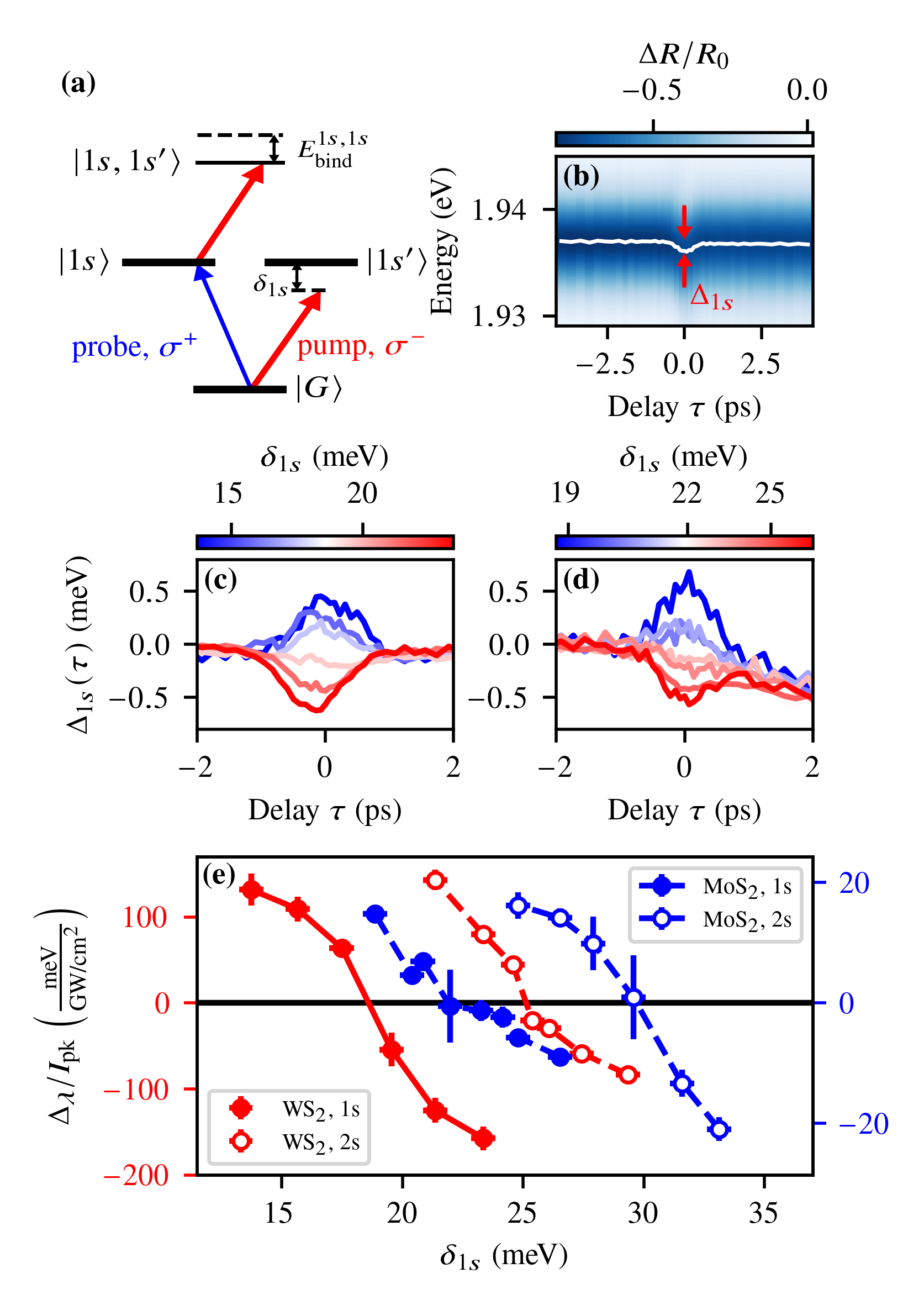}
\caption{\label{fig1} Cross-circular measurements. (a) Sketch of the energy levels when the $1s$ state is probed. In this case, the pump can drive the transition from the $\ket{1s}$ state in the $K$ valley to the BX state $\ket{1s,1s^\prime}$. When probing the $2s$ state the transition to the $\ket{2s,1s^\prime}$ BX state can be driven. (b) Differential reflection spectrum of the $1s$ state in MoS$_2$ as a function of the delay $\tau$  between pump and probe at a detuning of $\delta_{1s} = \SI{53}{\milli\electronvolt}$ and a pump intensity of $I_\text{pk} = \SI{176}{\mega\watt\per\centi\meter\squared}$. The white line shows the resonance energy at each delay step determined by a fit. From this, the amplitude of the Stark shift $\Delta_{1s}$ is extracted. (c),(d) $1s$ Stark shift in WS$_2$ and MoS$_2$ as a function of the delay for various detunings $\delta_{1s}$ and peak intensities of $I_\text{pk}\approx\SI{3.4}{\mega\watt\per\centi\meter\squared}$ and  $I_\text{pk}\approx\SI{41}{\mega\watt\per\centi\meter\squared}$, respectively. (e) Normalized Stark shift as a function of the detuning $\delta_{1s}$. The BX binding energy is extracted from the zero-crossing.
}
\end{figure}

%%%%%%%%%%%%%%%%%%%%%%%%%%%%%%%%%%%%%%%%%%%%%%%%%%%%%%%%%%%%%%%%%%%%%%%%%%%%%
%Cross-circular
%%%%%%%%%%%%%%%%%%%%%%%%%%%%%%%%%%%%%%%%%%%%%%%%%%%%%%%%%%%%%%%%%%%%%%%%%%%%%
\textit{Biexciton binding energies.}---
Excitons from opposite valleys interact attractively and form a bound biexciton (BX) state. This bound state can be addressed using cross-circularly polarized pump and probe pulses \cite{hao_neutral_2017, steinhoff_biexciton_2018, conway_direct_2022}, as schematically shown in Figure \ref{fig1}(a).
%%%%%%%%%%%%%%%%%%%%%%%%%%%%%%%%%%%%%%%%%%%%%%%%%%%%%%%%%%%%%%%%%%%%%%%%%%%%%
%Figure 1: BX energy shift sign-change
%%%%%%%%%%%%%%%%%%%%%%%%%%%%%%%%%%%%%%%%%%%%%%%%%%%%%%%%%%%%%%%%%%%%%%%%%%%%%
The pump pulse is detuned by $\delta_{1s}$ from the $\ket{1s^\prime}$ exciton in the $K^\prime$ valley, while the probe is resonant to either the $1s$ or $2s$ state $\ket{\lambda}$ in the $K$ valley. For a detuning larger than the BX binding energy $\delta_{1s} > E_\textrm{bind}^{\lambda, 1s}$, the polarization induced by the pump pulse is expected to cause a redshift of the probed state \cite{combescot_semiconductors_1992}. Figure \ref{fig1}(b) shows this shift for the $1s$ state in MoS$_2$, where we observe a redshift in the probe signal that persists only for the duration of the pump pulse, demonstrating the coherent nature of the interaction.
As the detuning is reduced and approaches the BX binding energy, the pump drives the transition between the $\ket{\lambda}$ exciton in the $K$ valley and the BX state $\ket{{\lambda,1s}^\prime}$. In resonance $\delta_{1s} \approx E_\textrm{bind}^{\lambda, 1s}$ this leads to an Autler-Townes-like splitting \cite{yong_biexcitonic_2018}, which we avoid by using sufficiently low pump intensities. For detunings below the BX binding energy $\delta_{1s} < E_\textrm{bind}^{\lambda, 1s}$, the probed state is expected to blueshift \cite{combescot_semiconductors_1992}. Figures \ref{fig1}(c) and (d) show the resulting Stark shift for the $1s$ state in WS$_2$ and MoS$_2$, which changes sign as the pump detuning is varied across the BX binding energy.
We use this characteristic zero-crossing [Fig.\,\ref{fig1}(e)] to determine the respective BX binding energy \cite{uto_interaction-induced_2024, wegerhoff_coherent_2025}. A summary of the extracted BX binding energies is given in Table \ref{tab:values}. 
%%%%%%%%%%%%%%%%%%%%%%%%%%%%%%%%%%%%%%%%%%%%%%%%%%%%%%%%%%%%%%%%%%%%%%%%%%%%%
%Table 1: BX binding energies + Interaction strengths
%%%%%%%%%%%%%%%%%%%%%%%%%%%%%%%%%%%%%%%%%%%%%%%%%%%%%%%%%%%%%%%%%%%%%%%%%%%%%
\begin{table*}
\caption{\label{tab:values}
Measured $1s$-$1s$ and $2s$-$1s$ BX binding energies $E_\text{bind}^{1s,1s}$ and $E_\text{bind}^{2s,1s}$, 
$1s$-$1s$ interaction strength $U_{1s1s}$ and $2s$-$1s$ to $1s$-$1s$ interaction strength ratio $U_{2s1s}/U_{1s1s}$ in WS$_2$ and MoS$_2$. The values for WSe$_2$ and MoSe$_2$ are taken from \cite{wegerhoff_coherent_2025}. 
}
\begin{ruledtabular}
\begin{tabular}{lcccc}
& WSe$_2$ \cite{wegerhoff_coherent_2025}& WS$_2$&MoSe$_2$ \cite{wegerhoff_coherent_2025}& MoS$_2$\\
\hline
\vspace{-7pt}\\
$E_\text{bind}^{1s,1s}$ (meV)        & $19.9\pm0.7$  & $18.6\pm0.6$  & $29.1\pm0.6$& $21.9\pm1.4$\\
\vspace{-7pt}\\
$E_\text{bind}^{2s,1s}$ (meV)            & $24.2\pm1.0$ & $25.1\pm0.5$   & $29.7\pm0.6$& $29.7\pm1.0$\\
&&&&\\
$U_{1s1s}$  ($\si{\micro\electronvolt\micro\meter\squared}$) &$0.43\pm0.09$ &$0.39\pm0.08$ & $0.127\pm0.029$ & $<0.1$\\ 
\vspace{-7pt}\\
$U_{2s1s}/U_{1s1s}$  & $1.19\pm0.09$ & $1.19\pm0.08$ & $1.08\pm0.12$& $1.39\pm0.12$\\
\end{tabular}
\end{ruledtabular}
\end{table*}
We note that this measurement probes the intervalley bright-bright BX, as both pump and probe only couple to bright exciton states. 

For WS$_2$ we extract a $1s$-$1s$ BX binding energy of $\SI{18.6\pm0.6}{\milli\electronvolt}$. To our knowledge this is the first report of the $1s$-$1s$ BX binding energy in a charge-controlled and h-BN encapsulated device. In Ref.\,\cite{conway_direct_2022} a value of $\SI{26\pm2}{\milli\electronvolt}$ was measured for a WS$_2$ monolayer on top of a Si/SiO$_2$ substrate. This is consistent with the reduced dielectric screening in the absence of h-BN encapsulation, which leads to larger exciton and BX binding energies \cite{kylanpaa_binding_2015,cam_symmetry-dependent_2022}.
Notably, WS$_2$ also hosts a $2s$-$1s$ BX with a binding energy of $\SI{25.1\pm0.5}{\milli\electronvolt}$.

For MoS$_2$ we measure a $1s$-$1s$ BX binding energy of $\SI{21.9\pm1.4}{\milli\electronvolt}$. This value is considerably smaller than the $\SI{60}{\milli\electronvolt}$ reported for the intervalley BX in CVD-grown MoS$_2$ on sapphire without charge control \cite{sie_intervalley_2015}. In contrast to WS$_2$, this discrepancy is unlikely to be explained by the different dielectric environment alone, but might be related to the lack of charge control.\label{txt:sie}  For the $2s$-$1s$ BX, we obtain a binding energy of $\SI{29.7\pm1.0}{\milli\electronvolt}$ (Table\,\ref{tab:values}). 
As can be seen in Figure \ref{fig1}(d), we observe a gradual redshift at positive delays in contrast to the measurements on WS$_2$ [Fig.\,\ref{fig1}(c)]. Fortunately, this gradual redshift can be easily separated during data analysis (see SM), so that the determination of the BX binding energy remains reliable.

For the $1s$-$1s$ BX, a perturbative treatment of the intervalley exchange interaction predicts binding energies comparable to our observations in the Mo-based monolayers (13--$\SI{24}{\milli\electronvolt}$), but values an order of magnitude smaller in the W-based monolayers ($\approx\SI{1.5}{\milli\electronvolt}$) \cite{cam_symmetry-dependent_2022}. Quantum Monte Carlo calculations yield values of about $\SI{20}{\milli\electronvolt}$ for all four materials \cite{kylanpaa_binding_2015,szyniszewski_binding_2017,mostaani_diffusion_2017}, in agreement with our values for WSe$_2$, WS$_2$, and MoS$_2$. For realistic carrier masses and screening parameters, these calculations robustly predict trions to be more strongly bound than BXs \cite{szyniszewski_binding_2017}. The exceptionally large $1s$-$1s$ BX binding energy observed in MoSe$_2$, which also exceeds its trion binding energy (see the SM), points to effects not included in these calculations. Hence, our measurements provide a benchmark.\label{txt:theory}

The $2s$-$1s$ BX binding energy exceeds the $1s$-$1s$ BX binding energy in WS$_2$, MoS$_2$, and WSe$_2$ (Table\,\ref{tab:values}). A simple picture offers a possible explanation. The four charge carriers of the studied BXs have nearly equal mass. The relative motion of the two excitons therefore requires a sizable kinetic energy $\hbar^2/(MR^2)$ to confine them within the range $R$ of their interaction, where $M$ is the total exciton mass. We approximate $R$ by the sum of the rms radii and use $M \approx 4\mu_r$, with the reduced exciton mass $\mu_r$ \cite{goryca_revealing_2019}. For the example of the $1s$-$1s$ BX in WS$_2$, this yields a kinetic energy of around $\SI{10}{\milli\electronvolt}$, which is comparable to the BX binding energy itself. The larger extent of the $2s$ exciton reduces this cost, resulting in a larger BX binding energy, even though the $2s$ exciton itself is less tightly bound. To our knowledge, no theoretical prediction for the $2s$-$1s$ BX in TMDC monolayers exists so far. However, calculations for the positronium molecule, the analog of a BX with equal electron and positron masses, show that a ground-state and an excited ($2p$) positronium atom form a bound state with a binding energy comparable to that of the ground state, despite its considerably larger extent \cite{varga_second_1998}.\label{txt:2s1s}

\begin{figure}
\includegraphics{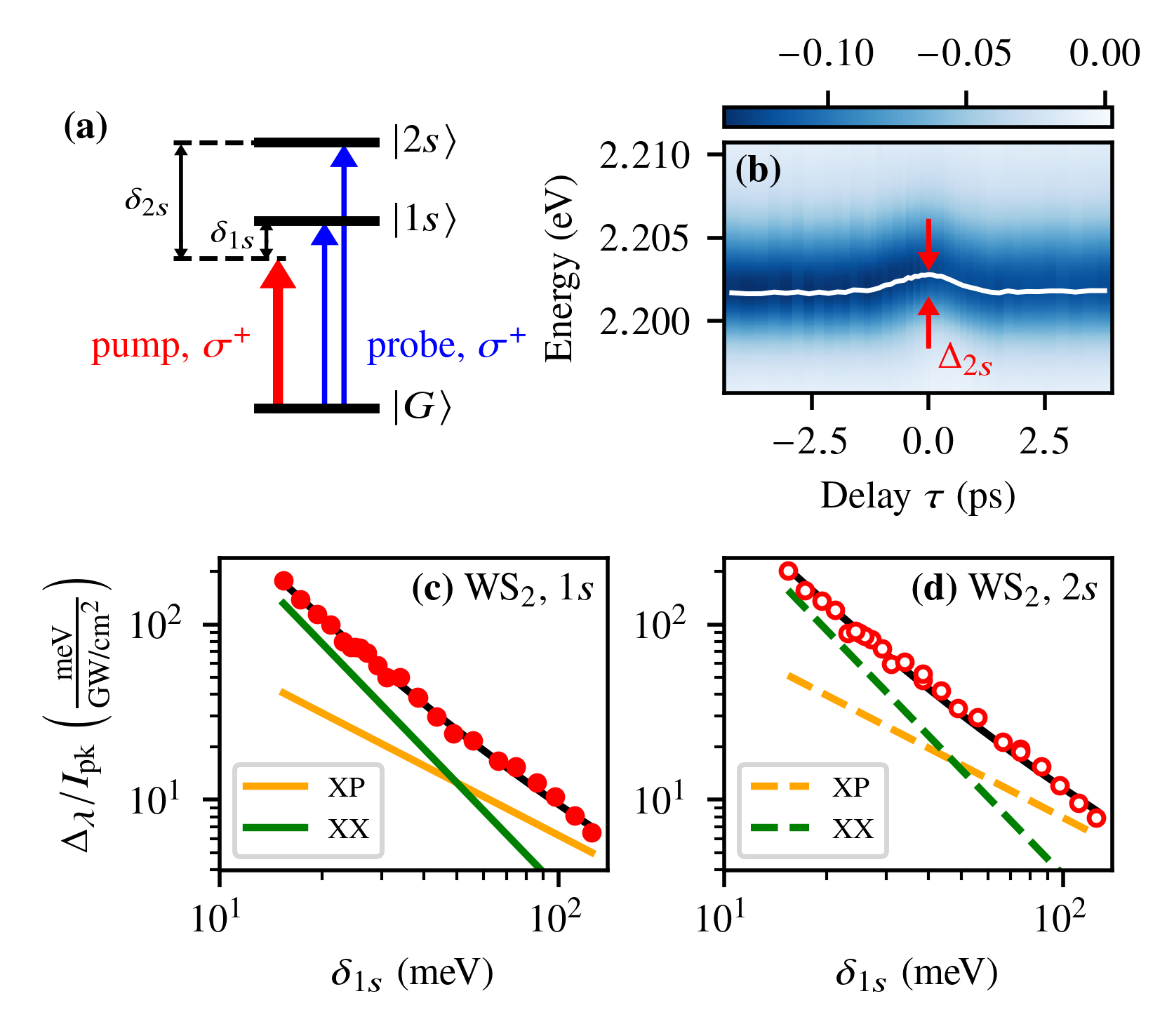}
\caption{\label{fig2} Co-circular measurements on WS$_2$. (a) The pump is red detuned to the $1s$ state, while the probe is tuned to the $1s$ or $2s$ resonance, respectively. 
(b) Differential reflection spectrum of the $2s$ state in WS$_2$ as a function of the delay between pump and probe ($\delta_{1s}=\SI{17}{\milli\electronvolt}$, $I_\text{pk} = \SI{6.5}{\mega\watt\per\centi\meter\squared}$). The resonance energy for each delay step is determined by a fit and shown by the white line. From this, the amplitude of the Stark shift $\Delta_\lambda$ is extracted. (c),(d) Detuning dependence of the $1s$ (filled symbols) and $2s$ Stark shift (open symbols). The black curve is the fit consisting of the sum of the XP (orange) and XX (green) contribution as given in Eq.\,(\ref{eq:shift_copol_approx}).
}
\end{figure}

%%%%%%%%%%%%%%%%%%%%%%%%%%%%%%%%%%%%%%%%%%%%%%%%%%%%%%%%%%%%%%%%%%%%%%%%%%%%%
%Co-circular measurements: repulsive exciton-exciton interaction
%%%%%%%%%%%%%%%%%%%%%%%%%%%%%%%%%%%%%%%%%%%%%%%%%%%%%%%%%%%%%%%%%%%%%%%%%%%%%
\textit{Repulsive exciton-exciton interaction strengths.}---
While the bound BX state gives rise to a sign change in the Stark shift under cross-circular excitation, we always expect a blueshift in co-circular configuration when employing a red-detuned pump, as illustrated in Figure \ref{fig2}(a).
%%%%%%%%%%%%%%%%%%%%%%%%%%%%%%%%%%%%%%%%%%%%%%%%%%%%%%%%%%%%%%%%%%%%%%%%%%%%%
%Figure 2: Co-circular measurements in WS2
%%%%%%%%%%%%%%%%%%%%%%%%%%%%%%%%%%%%%%%%%%%%%%%%%%%%%%%%%%%%%%%%%%%%%%%%%%%%%
The detuning dependence of this blueshift contains a contribution from the exciton-photon (XP) and the exciton-exciton (XX) interaction \cite{schmitt-rink_linear_1989, haug_quantum_2005}. The latter can be used to determine the repulsive exciton-exciton interaction strength \cite{uto_interaction-induced_2024, wegerhoff_coherent_2025}.

In our experiments we use a red-detuning $\delta_{1s}$ in the range of $\SI{10}{\milli\electronvolt}$ to $\SI{130}{\milli\electronvolt}$ of the pump with respect to the $1s$ exciton resonance. Since the detuning with respect to the $2s$ exciton state is always considerably larger, the polarization and Stark shift are predominantly induced via the coupling of the pump to the $1s$ exciton state \cite{wegerhoff_coherent_2025}. Therefore, the energy shift $\Delta_{\lambda}$ can be approximated as
\begin{align}\label{eq:shift_copol_approx}
\Delta_\lambda / I &= \Delta_\lambda^\text{XP} / I + \Delta_\lambda^\text{XX} / I \nonumber \\
&\approx a_{\lambda{1s}} \frac{1}{\delta_{1s}}
+ b_{\lambda {1s}} \frac{1}{\delta_{1s}^2}\quad,
\end{align}
where the parameters $a_{\lambda{1s}}$ and $b_{\lambda{1s}}$ subsume all the prefactors of the XP and XX contribution that are described within the framework of the semiconductor Bloch equations (SBEs) \cite{haug_quantum_2005, wegerhoff_coherent_2025}.
The XX contribution can be rewritten as
\begin{equation}\label{eq:XX_int}
    \Delta_{\lambda}^\text{XX}  = b_{\lambda {1s}} \frac{I}{\delta_{1s}^2} = n_{1s}  U_{\lambda 1s}
\end{equation}
where $n_{1s}$ denotes the density of virtual $1s$ excitons induced by the pump and $U_{\lambda 1s}$ the exciton-exciton interaction strength between the probed state $\lambda$ and the $1s$ state \cite{schmitt-rink_linear_1989, haug_quantum_2005, cunningham_resonant_2019, uto_interaction-induced_2024, wegerhoff_coherent_2025}. The virtual $1s$ exciton density is directly related to the XP contribution through the parameter $a_{1s1s}$ by
\begin{equation}\label{eq:virt_dens}
    n_{1s} / I = \frac{7}{8\pi} \frac{\,a_{1s1s}}{(r_{1s}^\text{B})^2} \frac{1}{\delta_{1s}^2}
\end{equation}
where $r_{1s}^\text{B}$ denotes the excitonic Bohr radius which was measured experimentally in Ref.\,\cite{goryca_revealing_2019}.

\begin{figure}
\includegraphics{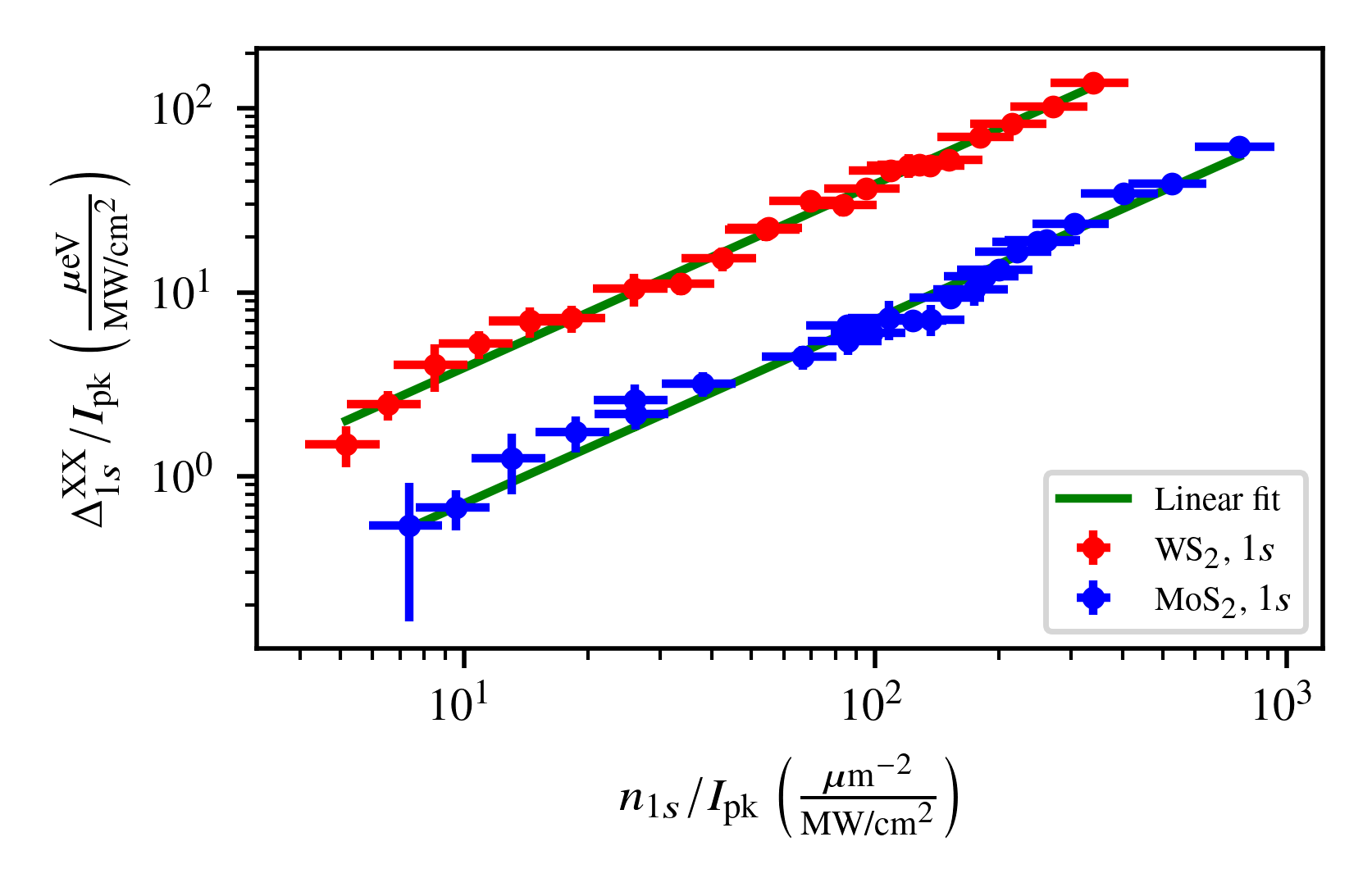}
\caption{\label{fig3} Determination of the $1s$-$1s$ interaction strengths in WS$_2$ and MoS$_2$. Based on the detuning dependence shown in Figures \ref{fig2}(c) and \ref{fig4}(d) the XX contribution to the Stark shift $\Delta^\text{XX}_{1s}$ is isolated by subtracting the fitted XP contribution. The detuning is converted to a virtual $1s$ exciton density using Eq.\,(\ref{eq:virt_dens}) such that the interaction strength follows from the slope of a linear fit (green lines).
}
\end{figure}

%%%%%%%%%%%%%%%%%%%%%%%%%%%%%%%%%%%%%%%%%%%%%%%%%%%%%%%%%%%%%%%%%%%%%%%%%%%%%
%Co-circular measurements on WS2
%%%%%%%%%%%%%%%%%%%%%%%%%%%%%%%%%%%%%%%%%%%%%%%%%%%%%%%%%%%%%%%%%%%%%%%%%%%%%
A typical co-circular Stark shift measurement is shown in Figure \ref{fig2}(b) for the example of the $2s$ state in WS$_2$. We observe a blueshift that, similar to the cross-circular measurements, reaches its maximum at a time delay of zero and vanishes completely in the absence of the pump.
To isolate the XX contribution, we measure the Stark shift as a function of the detuning $\delta_{1s}$ as shown in Figures \ref{fig2}(c) and \ref{fig2}(d) for WS$_2$. 
From the fit of Eq.\,(\ref{eq:shift_copol_approx}) to the data, we obtain the fit parameters $a_{1s1s}$, $b_{1s1s}$ and $a_{2s1s}$, $b_{2s1s}$ for the $1s$ and $2s$ detuning dependencies, respectively.
This allows us to plot the XX contribution $\Delta_{1s}^\text{XX} / I_\text{pk}$ as a function of the virtual exciton density $n_{1s} / I_\text{pk}$ calculated using Eq.\,(\ref{eq:virt_dens}) [Fig.\,\ref{fig3}].
%%%%%%%%%%%%%%%%%%%%%%%%%%%%%%%%%%%%%%%%%%%%%%%%%%%%%%%%%%%%%%%%%%%%%%%%%%%%%
%Figure 3: 1s-1s interaction strengths
%%%%%%%%%%%%%%%%%%%%%%%%%%%%%%%%%%%%%%%%%%%%%%%%%%%%%%%%%%%%%%%%%%%%%%%%%%%%%
The $1s$-$1s$ interaction strength $U_{1s1s}$ then follows from a linear fit as shown in Figure \ref{fig3} and described by Eq.\,(\ref{eq:XX_int}), while the ratio between the $2s$-$1s$ and $1s$-$1s$ interaction strength is directly given by the ratio of the fit parameters $U_{2s1s} / U_{1s1s} = b_{2s1s} / b_{1s1s}$. A summary of the exciton-exciton interaction strengths is given in Table \ref{tab:values}.

In WS$_2$ we measure a $1s$-$1s$ interaction strength of $\SI{0.39\pm0.08}{\micro\electronvolt \micro \meter \squared}$, consistent with the value measured in Ref.\,\cite{barachati_interacting_2018} and close to the value in WSe$_2$ \cite{wegerhoff_coherent_2025}. A similar interaction strength in WS$_2$ and WSe$_2$ is expected due to their nearly identical Bohr radii \cite{shahnazaryan_exciton-exciton_2017, goryca_revealing_2019}. Moreover, we find that the ratio $U_{2s1s}/U_{1s1s}$ is identical in both materials. 

\begin{figure}
\includegraphics{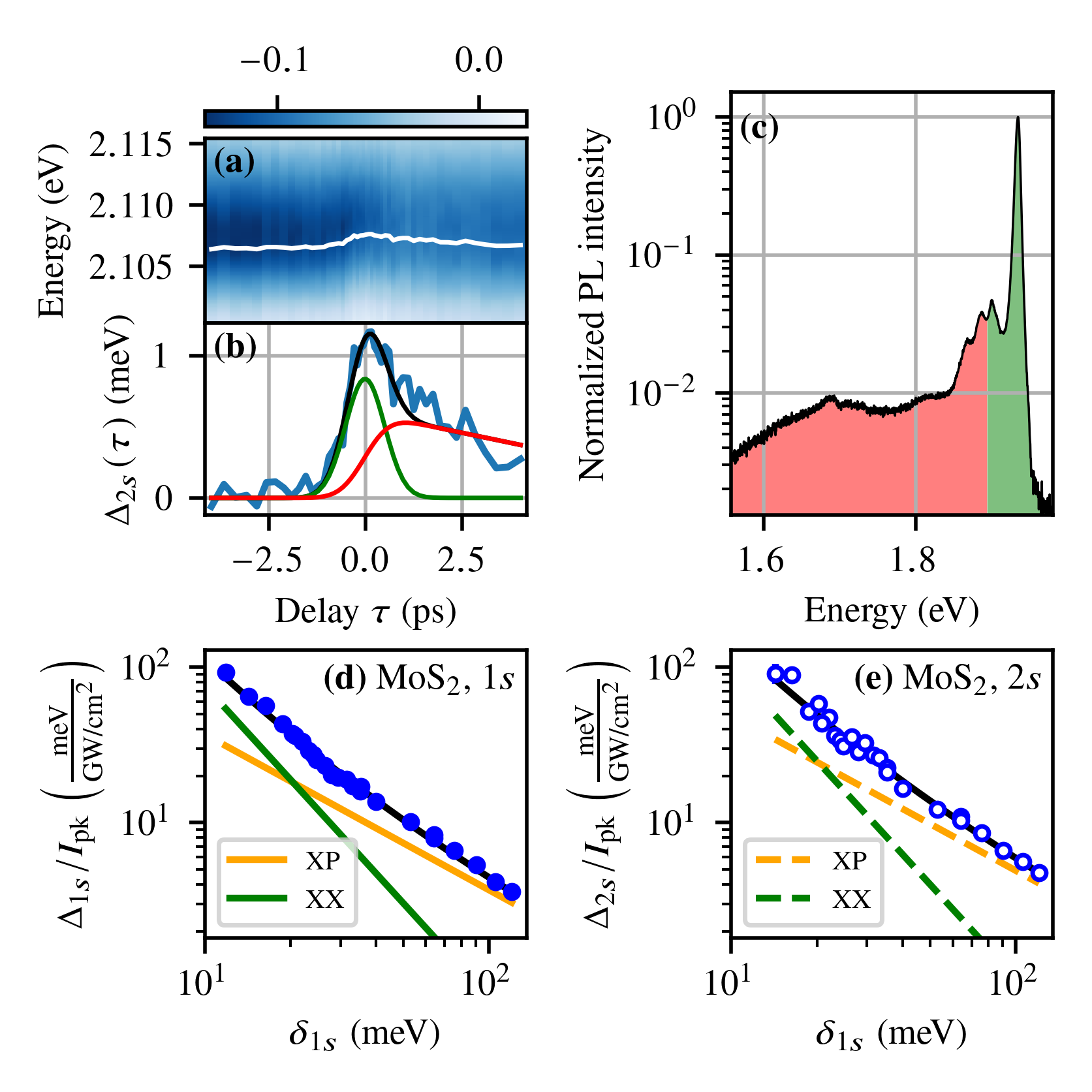}
\caption{\label{fig4}  Co-circular measurements on MoS$_2$. (a) Stark shift measurement of the $2s$ state ($\delta_{1s}=\SI{16}{\milli\electronvolt}$, $I_\text{pk} = \SI{8.7}{\mega\watt\per\centi\meter\squared}$). At positive delays, the resonance does not fully recover, as indicated by a residual energy shift and linewidth broadening. The energy shift, $\Delta_{2s}(\tau)$, is indicated by the white line and shown separately in (b). To isolate the coherent Stark shift, we fit $\Delta_{2s}(\tau)$ with a model comprising a coherent Gaussian contribution (green) and an incoherent background (red) 
(see the SM for details). (c) Photoluminescence spectrum at charge neutrality under illumination with a green ($\SI{2.384}{\electronvolt}$) continuous-wave laser. Apart from the emission of the neutral exciton and trion (green), we observe weak broadband emission down to $\SI{1.5}{\electronvolt}$ which we attribute to defects in the MoS$_2$ monolayer \cite{greben_intrinsic_2020, mitterreiter_role_2021}.
(d),(e) Detuning dependence of the $1s$ (filled symbols) and $2s$ Stark shift (open symbols). The black curve is the fit consisting of the sum of the XP (orange) and XX (green) contribution as given in Eq.\,(\ref{eq:shift_copol_approx}).}
\end{figure}

%%%%%%%%%%%%%%%%%%%%%%%%%%%%%%%%%%%%%%%%%%%%%%%%%%%%%%%%%%%%%%%%%%%%%%%%%%%%%
%Co-circular measurements on MoS2
%%%%%%%%%%%%%%%%%%%%%%%%%%%%%%%%%%%%%%%%%%%%%%%%%%%%%%%%%%%%%%%%%%%%%%%%%%%%%
In MoS$_2$ we observe additional contributions to the probe signal beyond the coherent Stark effect as can be seen in Figure \ref{fig4}(a) for the example of the $2s$ state. 
%%%%%%%%%%%%%%%%%%%%%%%%%%%%%%%%%%%%%%%%%%%%%%%%%%%%%%%%%%%%%%%%%%%%%%%%%%%%%
%Figure 4: Co-circular measurements in MoS2
%%%%%%%%%%%%%%%%%%%%%%%%%%%%%%%%%%%%%%%%%%%%%%%%%%%%%%%%%%%%%%%%%%%%%%%%%%%%%
At positive time delays, the resonance exhibits a persisting blueshift accompanied by linewidth broadening. The presence of such incoherent contributions indicates residual absorption despite the red-detuned pump. To isolate the coherent Stark shift, we therefore account for an incoherent background, as shown in Figure \ref{fig4}(b) (see the SM for details).
To rule out that those incoherent effects are device-specific, we fabricated a second device featuring a MoS$_2$ monolayer sourced from a different supplier. In both devices we observe the same behavior of incoherent contributions that dominate at small detunings and whose amplitudes follow a $1/\delta_{1s}^2$ dependence (see the SM).

We suggest that this residual absorption is facilitated by naturally occurring chalcogen defects in the MoS$_2$ monolayer. It is known that MoS$_2$ features the lowest formation energy for chalcogen defects among the most used TMDCs WSe$_2$, WS$_2$, MoS$_2$ and MoSe$_2$ resulting in higher defect densities and a large density of empty mid-gap states energetically extending far below the exciton resonance energy \cite{noh_stability_2014, hong_exploring_2015, jeong_spectroscopic_2019}. Such defect states are commonly observed in photoluminescence (PL) measurements \cite{greben_intrinsic_2020, mitterreiter_role_2021}. We investigate the presence of defects through PL measurements. As shown in Figure \ref{fig4}(c) we observe weak broadband emission below the neutral exciton, likely originating from chalcogen defects. Crucially, this PL emission persists under red-detuned, pulsed pumping as used in the Stark shift measurements. Furthermore, PL excitation (PLE) spectroscopy reveals that the PL excitation efficiency exhibits the same $1/\delta_{1s}^2$ dependence as the magnitude of the incoherent contributions (see the SM). Since direct absorption by defects is vanishingly small \cite{sigger_ultra-sensitive_2022}, we suspect that the red-detuned pump first creates a virtual $1s$ exciton population, whose density scales as $1/\delta_{1s}^2$, from which population is subsequently transferred into real defect states. A possible mechanism for this transfer could be exciton-defect hybridization \cite{refaely-abramson_defect-induced_2018, bretscher_rational_2021}.

The detuning dependencies  of the coherent Stark shift in MoS$_2$ are shown in Figures \ref{fig4}(d) and \ref{fig4}(e) and are fitted by Eq.\,(\ref{eq:shift_copol_approx}), following the same procedure as for WS$_2$. However, in contrast to WS$_2$, the XX contribution  exceeds the XP contribution only at the smallest detunings.\label{txt:xxxp} While this is a hallmark of weak XX interaction, this also renders the isolation of the XX contribution shown in Figure \ref{fig3} more prone to errors. We extract $1s$-$1s$ interaction strengths of $\SI{0.071\pm0.015}{\micro\electronvolt\micro\meter\squared}$ and $\SI{0.043\pm0.009}{\micro\electronvolt\micro\meter\squared}$ for the two MoS$_2$ devices, respectively. The discrepancy between the two extracted values highlights the uncertainty of this determination, which relies heavily on a few small-detuning data points.\label{txt:incoh} 
We therefore refrain from specifying a nominal value for the $1s$-$1s$ interaction strength, but  find that it is smaller than the one in MoSe$_2$  for both devices.\label{txt:certainty} Accordingly, we report a conservative upper bound of \SI{0.1}{\micro\electronvolt\micro\meter\squared} as given in Table \ref{tab:values}. Beyond the technical challenges in determining the interaction strength in MoS$_2$, one may speculate that the presence of defects also reduces the $1s$-$1s$ interaction strength. However, our measurements cannot distinguish such a reduction from an intrinsically small interaction strength.\label{txt:defects}

The interaction between same-valley excitons is dominated by electron and hole exchange, which requires a spatial overlap of the exciton wavefunctions. The $1s$-$1s$ interaction strength is estimated \cite{shahnazaryan_exciton-exciton_2017} as $U_{1s1s}^\text{th} \approx 2\,E_B (r_{1s}^\text{B})^2$, with the exciton binding energy $E_B$. Since $E_B$ scales approximately as $1/r_{1s}^\text{B}$, this gives $U_{1s1s}^\text{th} \propto r_{1s}^\text{B}$, i.e., larger interaction strengths in the W-based monolayers ($r_{1s}^\text{B} \approx 1.4$--$\SI{1.5}{\nano\meter}$) than in the Mo-based ones ($r_{1s}^\text{B} \approx 0.9$--$\SI{1.0}{\nano\meter}$; see the SM). In a quantitative comparison of our extracted $1s$-$1s$ interaction strengths with this estimate, we find that theory overestimates them in all four materials, by a factor of 1.5--2 in the W-based and of 3 or more in the Mo-based monolayers. The measured difference between W- and Mo-based monolayers is therefore considerably larger than expected.\label{txt:bohr}

Our extracted interaction strengths $U_{\lambda 1s}$ depend on the experimentally determined Bohr radii from Ref.~\cite{goryca_revealing_2019}, which are an input parameter for the determination of the virtual exciton density [Eqs.\,(\ref{eq:XX_int}) and (\ref{eq:virt_dens})]. In contrast, the ratio $U_{2s1s}/U_{1s1s}$ is independent of the Bohr radius in two respects. Experimentally, both interaction strengths are determined from the same virtual density of $1s$ excitons, so that the Bohr radius and the intensity calibration cancel in the ratio. Theoretically, the ratio is governed mainly by the relative sizes of the $2s$ and $1s$ exciton wavefunctions. Since both scale linearly with the Bohr radius, their ratio is expected to be similar in all materials. We find a value of around $1.2$ for all four materials (Table\,\ref{tab:values}), in agreement with our calculations \cite{wegerhoff_coherent_2025}.\label{txt:ratio}

%%%%%%%%%%%%%%%%%%%%%%%%%%%%%%%%%%%%%%%%%%%%%%%%%%%%%%%%%%%%%%%%%%%%%%%%%%%%%
%Conclusion and outlook
%%%%%%%%%%%%%%%%%%%%%%%%%%%%%%%%%%%%%%%%%%%%%%%%%%%%%%%%%%%%%%%%%%%%%%%%%%%%%
\textit{Conclusion and outlook.}---
We used the optical Stark effect to quantify the repulsive and attractive interaction between $2s$ and $1s$ excitons in WS$_2$ and MoS$_2$ monolayers. 
Tungsten-based monolayers exhibit significantly stronger $1s$-$1s$ interactions than their molybdenum-based counterparts, in line with their larger Bohr radii, although the difference is considerably larger than theoretically expected. In MoS$_2$,  the measured interaction strength is  particularly low, potentially due to the presence of chalcogen defects which we observe in photoluminescence measurements.\label{txt:conclusion}
The role of defects in modifying excitonic properties presents an interesting direction for future research.
Furthermore, we observed $2s$-$1s$ biexcitons in both WS$_2$ and MoS$_2$, whose binding energies exceed those of $1s$-$1s$ biexcitons. 
Together with our results on WSe$_2$ and MoSe$_2$, this work provides a comprehensive dataset of exciton–exciton interactions in the most widely studied TMDC monolayers, providing important benchmarks for theoretical models and a quantitative basis for predicting and engineering the properties of complex heterostructures.

%%%%%%%%%%%%%%%%%%%%%%%%%%%%%%%%%%%%%%%%%%%%%%%%%%%%%%%%%%%%%%%%%%%%%%%%%%%%%
%Acknowledgments
%%%%%%%%%%%%%%%%%%%%%%%%%%%%%%%%%%%%%%%%%%%%%%%%%%%%%%%%%%%%%%%%%%%%%%%%%%%%%
\textit{Acknowledgments.}---
We thank Yannick Möller for early contributions to the sample fabrication. We also thank Nadine Leisgang and Moritz Scharfstädt for insightful discussions and careful reading of the manuscript.
We acknowledge funding from the Deutsche Forschungsgemeinschaft (DFG) through the Cluster of Excellence Matter and Light for Quantum Computing (ML4Q) EXC 2004/1–390534769.

%%%%%%%%%%%%%%%%%%%%%%%%%%%%%%%%%%%%%%%%%%%%%%%%%%%%%%%%%%%%%%%%%%%%%%%%%%%%%
%Bibliography
%%%%%%%%%%%%%%%%%%%%%%%%%%%%%%%%%%%%%%%%%%%%%%%%%%%%%%%%%%%%%%%%%%%%%%%%%%%%%
%% bibliography inlined from paper_arxiv.bbl

\clearpage
\onecolumngrid
\begin{center}
\textbf{\large Supplemental Material}
\end{center}
\vspace{1em}
\twocolumngrid
\setcounter{figure}{0}
\setcounter{table}{0}
\setcounter{equation}{0}
\setcounter{section}{0}
\setcounter{secnumdepth}{3}% PRL style suppresses section numbers; restore them for the SM
\renewcommand{\thefigure}{S\arabic{figure}}
\renewcommand{\thetable}{S\arabic{table}}
\renewcommand{\theequation}{S\arabic{equation}}
\renewcommand{\theHfigure}{S\arabic{figure}}
\renewcommand{\theHtable}{S\arabic{table}}
\renewcommand{\theHequation}{S\arabic{equation}}

%%%%%%%%%%%%%%%%%%%%%%%%%%%%%%%%%%%%%%%%%%%%%%%%%%%%%%%%%%%%%%%%%%%%%%%%%%%%%
%Supplemental material
%%%%%%%%%%%%%%%%%%%%%%%%%%%%%%%%%%%%%%%%%%%%%%%%%%%%%%%%%%%%%%%%%%%%%%%%%%%%%
In the first sections of this supplemental material, we describe the device geometry, fabrication and experimental setup, which are largely identical to the methods used in our previous work on WSe$_2$ and MoSe$_2$ \cite{wegerhoff_coherent_2025}. We then characterize the charge neutrality of the devices and the influence of the pump on the carrier density, and compare the exciton, trion and BX binding energies of all four materials. Following this, we describe the data analysis used to separate the coherent and incoherent contributions. Finally, we compare the results obtained from the two MoS$_2$ devices and discuss the incoherent contributions and photoluminescence excitation measurements in more detail.
%%%%%%%%%%%%%%%%%%%%%%%%%%%%%%%%%%%%%%%%%%%%%%%%%%%%%%%%%%%%%%%%%%%%%%%%%%%%%
%Details about the devices
%%%%%%%%%%%%%%%%%%%%%%%%%%%%%%%%%%%%%%%%%%%%%%%%%%%%%%%%%%%%%%%%%%%%%%%%%%%%%
\section{Device geometries}\label{ap:device_tmm}
The structure of our devices is shown in Figure \ref{figS1:devices}(a). In the main text we show the data for the WS$_2$ device and the first MoS$_2$ device, which we call MoS$_2$ D1 in the following. We refer to the second MoS$_2$ device as MoS$_2$ D2.
The layer thicknesses are summarized in Table \ref{tabS1:stackparams}. The thicknesses of the h-BN and gold layers were measured using atomic force microscopy. A transfer matrix calculation is used to determine the field enhancement factor $f_\text{FEF} = \vert \mathcal{E}^\text{ML} \vert/\vert\mathcal{E}^\text{in}\vert$ as given in the second part of Table\,\,\ref{tabS1:stackparams}. The field enhancement factor describes how the electric field amplitude of an incoming wave $\mathcal{E}^\text{in}$ is related to the electric field amplitude at the monolayer (ML) $\mathcal{E}^\text{ML}$ and is used to calculate the peak intensity reaching the monolayer. Furthermore, the Purcell factor $f_\text{purcell}$, relating the radiative width $\gamma_{r_0}$ of the ML exciton in vacuum to its width $\gamma_r = f_\text{purcell}\,\gamma_{r_0}$ within the stack, can be calculated using transfer matrices \cite{wild_algorithms_2020}. 
For our devices we obtain $f_\text{purcell} \approx 1.5$, so that the radiative contribution to the exciton linewidth is enhanced with respect to the vacuum value. Since the total linewidth is the sum of radiative and non-radiative contributions $\gamma = \gamma_r + \gamma_{nr}$ this partly accounts for the larger total linewidths observed here compared to reports on similarly encapsulated MLs \cite{roch_spin-polarized_2019}.

%%%%%%%%%%%%%%%%%%%%%%%%%%%%%%%%%%%%%%%%%%%%%%%%%%%%%%%%%%%%%%%%%%%%%%%%%%%%%
%Details about the device fabrication
%%%%%%%%%%%%%%%%%%%%%%%%%%%%%%%%%%%%%%%%%%%%%%%%%%%%%%%%%%%%%%%%%%%%%%%%%%%%%
\section{Device fabrication}
\begin{figure}
\includegraphics[width = 9.5cm]{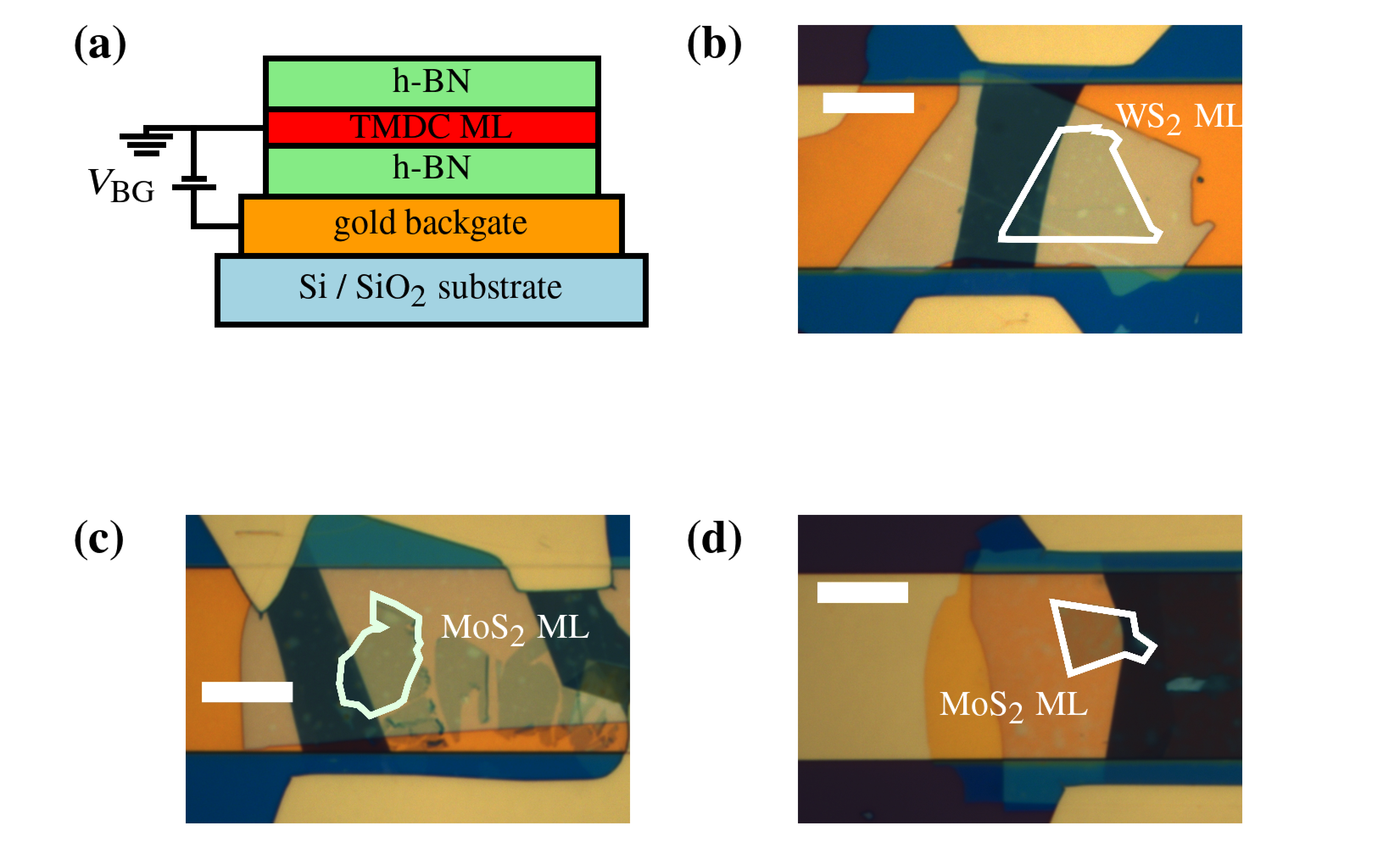}
\caption{\label{figS1:devices} (a) Schematic of the van-der-Waals heterostructure used for all three devices. Optical micrographs of the (b) WS$_2$ device, (c) MoS$_2$ D1 and (d) MoS$_2$ D2. The scale bar indicates $\SI{10}{\micro\meter}$.}
\end{figure}

The bulk crystals (see third part of Table\,\ref{tabS1:stackparams}) were exfoliated onto Si/SiO$_2$ wafers ($\SI{90}{\nano\meter}$ thick SiO$_2$ top layer) and automatically searched with a setup and algorithm as described in \cite{uslu_open-source_2024}. The flakes are stacked using a dry-transfer technique \cite{zomer_fast_2014} employing a polycarbonate (PC) film on top of a polydimethylsiloxane (PDMS) dome. The full stack is then deposited onto a Si/SiO$_2$ ($\SI{285}{\nano\meter}$ thick SiO$_2$ top layer) substrate with a pre-patterned gold backgate. The pre-patterned gold structures were fabricated via electron-beam lithography and thermal gold evaporation with a thin chromium layer between the gold and the substrate to improve the adhesion ($\SI{5}{\nano\meter}$ chromium and $\SI{80}{\nano\meter}$ gold). The TMDC monolayer is contacted using a graphite flake. The contact to the graphite flake is established by contacts defined by a second electron-beam lithography and gold evaporation step. Optical micrographs of the devices are shown in Figures \ref{figS1:devices}(b)-(d).
%%%%%%%%%%%%%%%%%%%%%%%%%%%%%%%%%%%%%%%%%%%%%%%%%%%%%%%%%%%%%%%%%%%%%%%%%%%%%
%Figure with geometry + Table with all the stack parameters
%%%%%%%%%%%%%%%%%%%%%%%%%%%%%%%%%%%%%%%%%%%%%%%%%%%%%%%%%%%%%%%%%%%%%%%%%%%%%
\begin{table}
\caption{\label{tabS1:stackparams} Layer thicknesses, transfer matrix calculations and bulk crystal suppliers of the WS$_2$ and MoS$_2$ devices.}
\begin{ruledtabular}
\begin{tabular}{lccc}
  & \multicolumn{3}{c}{Thickness ($\si{\nano\meter}$)}\\
Layer  & WS$_2$ & MoS$_2$ D1 & MoS$_2$ D2\\
\hline
vacuum & semi-infinite &  semi-infinite &  semi-infinite\\
h-BN (top)    & $24.0\pm2.0$        &$21.4\pm1.0$       & $18.6\pm1.0$\\
TMDC             & $0.7\pm0.2$     &$0.7\pm0.2$       &$0.7\pm0.2$\\
h-BN (bottom)  & $29.0\pm2.0$        &$34.0\pm1.0$       & $25.9\pm1.0$\\
gold          & $97.0\pm2.0$      &$105.0\pm1.0$       & $92.6\pm1.0$\\
SiO$_2$ & $285$          & $285$         & $285$\\
silicon   & semi-infinite &  semi-infinite &  semi-infinite\\
\hline
\\
& \multicolumn{3}{c}{Transfer matrix calculations}\\
& WS$_2$ & MoS$_2$ D1 & MoS$_2$ D2\\
\hline
$\vert f_\text{FEF} \vert$ & $1.64\pm0.06$& $1.767\pm0.023$& $1.726\pm0.031$\\
$f_\textrm{purcell}$ & $1.41\pm0.10$& $1.61\pm0.04$& $1.55\pm0.05$\\
\hline
\\
  & \multicolumn{3}{c}{Suppliers}\\
 Material  & WS$_2$ & MoS$_2$ D1 & MoS$_2$ D2\\
\hline
h-BN & \multicolumn{3}{c}{2D semiconductors}\\
graphite & \multicolumn{3}{c}{NGS Naturgraphit}\\
TMDC & HQ Graphene & HQ Graphene & 2D semi.\\
\end{tabular}
\end{ruledtabular}
\end{table}

%%%%%%%%%%%%%%%%%%%%%%%%%%%%%%%%%%%%%%%%%%%%%%%%%%%%%%%%%%%%%%%%%%%%%%%%%%%%%
%Details about the pump-probe setup
%%%%%%%%%%%%%%%%%%%%%%%%%%%%%%%%%%%%%%%%%%%%%%%%%%%%%%%%%%%%%%%%%%%%%%%%%%%%%
\section{Experimental setup}\label{sec:setup}
\begin{figure}
\includegraphics[width=8.5cm]{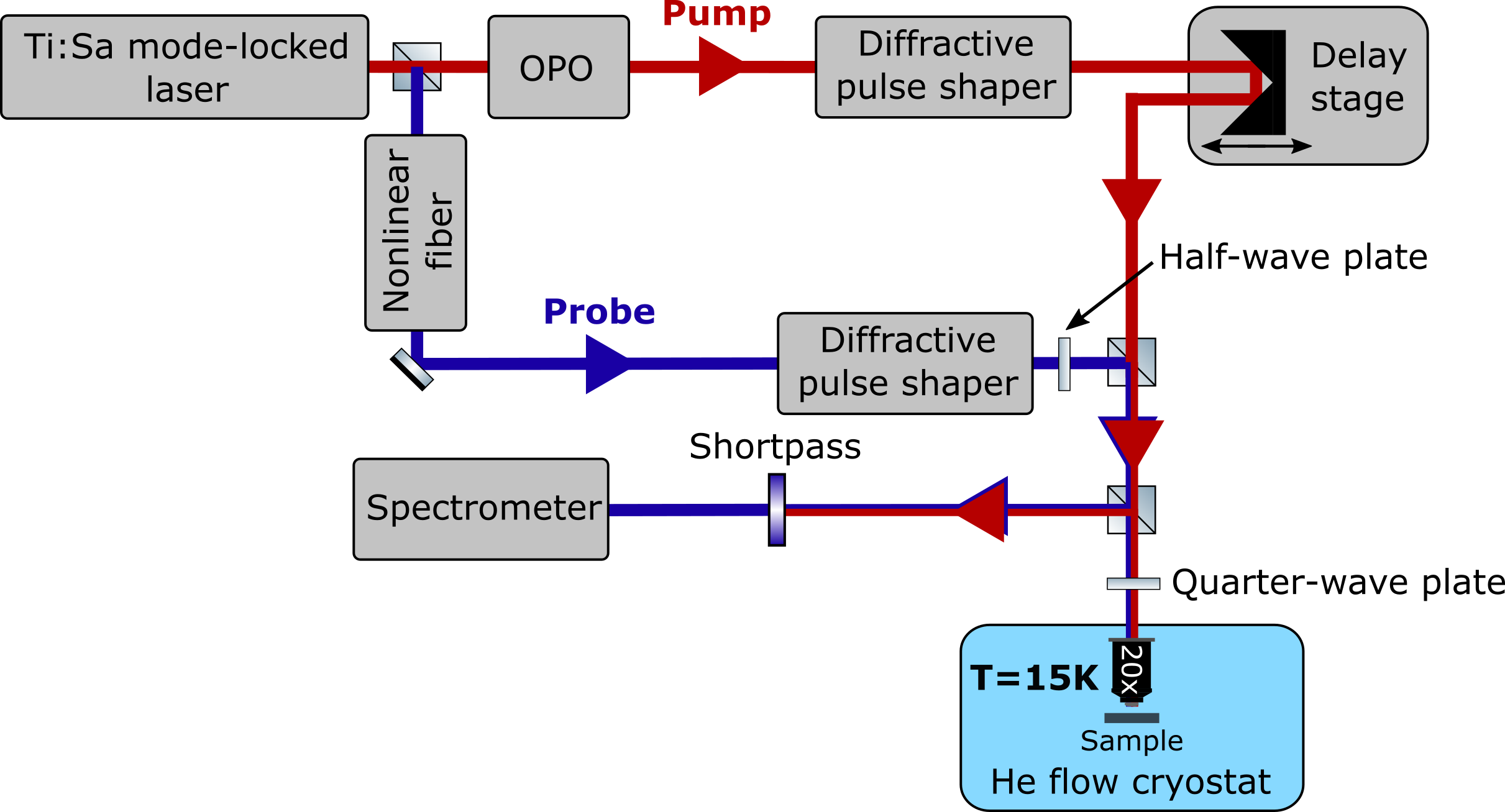}
\caption{\label{figS3:setup} Sketch of the confocal pump-probe setup in reflection geometry.}
\end{figure}

A sketch of the confocal pump-probe setup in reflection geometry is shown in Figure \ref{figS3:setup}. 
A mode-locked Ti:Sa laser produces $\approx \SI{150}{\femto\second}$ pulses at a repetition rate of $\SI{80}{\mega\hertz}$ (Coherent, Chameleon Ultra 2). The laser beam is split into a pump and probe beam using a beam splitter. The delay between the pump and probe pulses is controlled through a delay stage in the pump arm, before recombining the pulses with another beam splitter.
For the pump an OPO with intracavity frequency-doubling is used to generate pulses in the visible (APE, OPO-X VIS).
For the probe a nonlinear photonic crystal fiber (NKT photonics, femtowhite 800) is used to generate broadband pulses.  
The bandwidth of the pump and probe pulses are both adjusted using diffractive pulse shapers. The bandwidth of the pump pulses is reduced to a wavelength interval of around $\SI{0.8}{\nano\metre}$ to $\SI{3}{\nano\metre}$ yielding pulse durations between $\SI{1000}{\femto\second}$ and $\SI{300}{\femto\second}$, whereas the probe pulses feature a bandwidth of $\SI{10}{\nano\meter}$ to $\SI{20}{\nano\meter}$ with a pulse duration between $\SI{1000}{\femto\second}$ and $\SI{400}{\femto\second}$. The pump pulse durations are measured using an interferometric autocorrelator. The probe pulse durations are estimated based on the crosscorrelation of pump and probe and the pump pulse duration. The power of the pump and probe pulses are each adjusted using an acousto-optic modulator (AOM). An average power of $\leq \SI{30}{\nano\watt}$ reaching the sample was used for the probe, whereas an average power in the range of $\SI{5}{\micro\watt}$ to $\SI{1500}{\micro\watt}$ was typically used for the pump resulting in peak intensities on the order of $\SI{1}{\mega\watt\per\centi\meter\squared}$ to $\SI{300}{\mega\watt\per\centi\meter\squared}$ at the position of the ML. A quarter-wave plate in front of the cryostat is used to polarize pump and probe circularly. While the circular polarization of the pump is kept fixed, a half-wave plate in the probe arm is used to switch between left- and right-hand circularly polarized light. The sample is mounted onto a cold finger reaching $\approx \SI{15}{\kelvin}$ in a custom closed-loop Helium-flow cryostat (Cryovac, Konti Micro with Lakeshore RGC4 recirculator). The $20\times$ microscope objective (Olympus, UPLFLN 20X) with NA=$0.5$ is located within the cryostat (but not actively cooled) and separated from the sample by a $\SI{170}{\micro\meter}$ thick glass window attached to the heat shield which is cooled by the exhaust gas. The probe pulses are focused to a diffraction-limited spot with a $1/e^2$ radius of $\SI{0.7}{\micro\meter}$, while the pump pulses feature an approximately four times larger spot size. The reflected probe is coupled into a single-mode fiber realizing a confocal setup. The probe spectrum is measured using a spectrometer and CCD camera (Teledyne Princeton Instruments, SpectraPro HRS-500-MS and Pixis 100BR). The reflected pump is blocked using a shortpass filter.

%%%%%%%%%%%%%%%%%%%%%%%%%%%%%%%%%%%%%%%%%%%%%%%%%%%%%%%%%%%%%%%%%%%%%%%%%%%%%
%Charge neutrality
%%%%%%%%%%%%%%%%%%%%%%%%%%%%%%%%%%%%%%%%%%%%%%%%%%%%%%%%%%%%%%%%%%%%%%%%%%%%%
\section{Gate dependence and charge neutrality}\label{sec:cnp}
Free carriers dress the excitons into exciton-polarons and thereby modify both the exciton resonances and their interactions. All pump-probe measurements are therefore performed at a fixed backgate voltage at which the monolayer is charge neutral. In this section, we describe our criterion for charge neutrality based on the gate-dependent reflectance (Sec.~\ref{sec:cnp_maps}) and use the $2s$ exciton to estimate an upper bound on the residual carrier density (Sec.~\ref{sec:cnp_density}). Finally, we show that the devices remain charge neutral in the presence of the pump (Secs.~\ref{sec:cnp_pump} and \ref{sec:cnp_negdelay}).

\subsection{Gate-dependent reflectance and choice of the measurement voltage}\label{sec:cnp_maps}
\begin{figure*}
\includegraphics{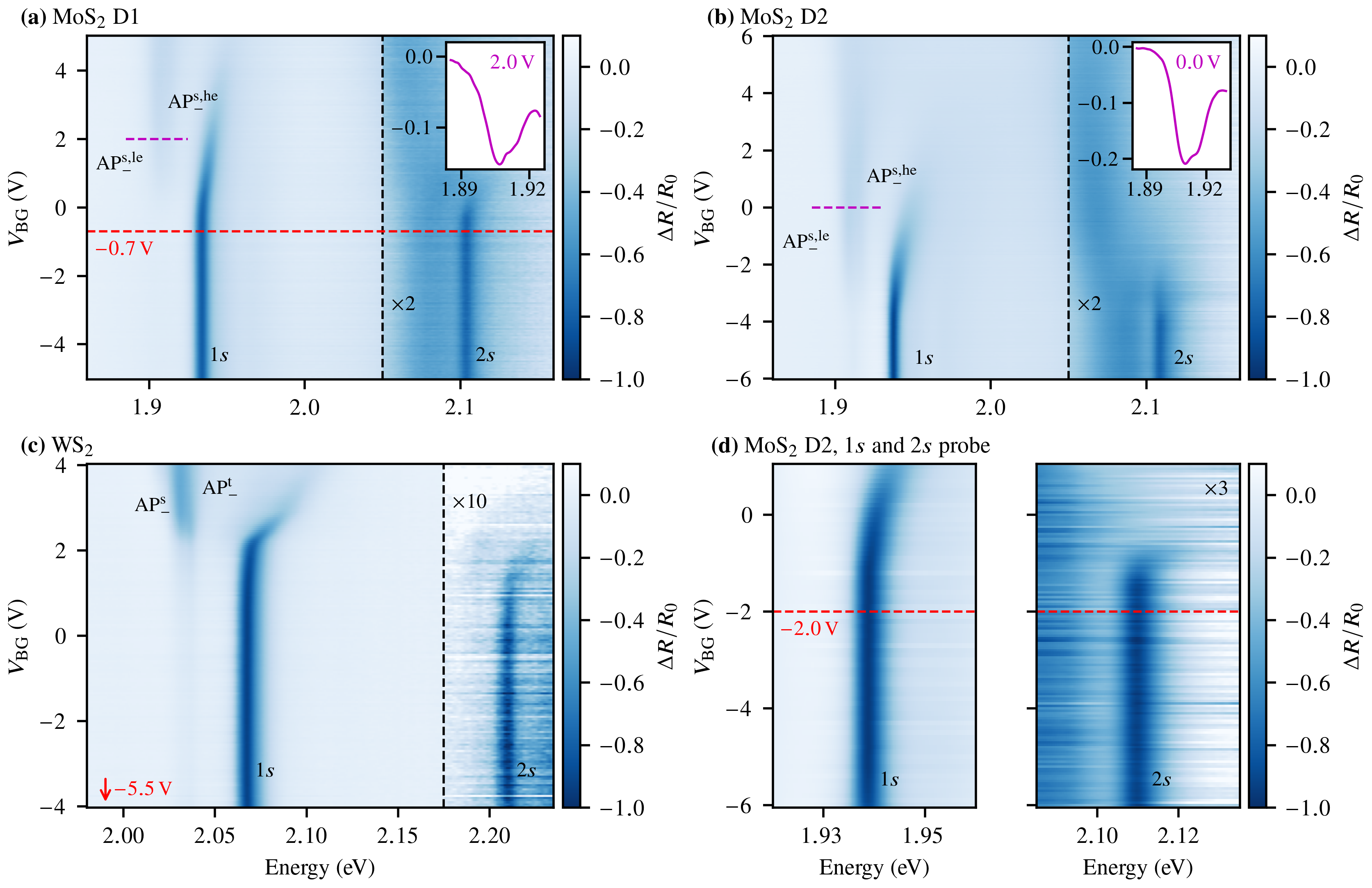}
\caption{\label{figS2a:gatemaps} Differential reflectance $\Delta R/R_0$ as a function of the backgate voltage $V_\text{BG}$ for (a) MoS$_2$ D1, (b) MoS$_2$ D2 and (c) WS$_2$, measured with a broadband probe. The $2s$ region (right of the black dashed line) is multiplied by the indicated factor. The insets show line cuts at the voltages marked by the magenta dashed lines, where the two unresolved AP branches result in an asymmetric AP line. (d) MoS$_2$ D2 measured with the narrowband $1s$ (left) and $2s$ (right) probe at the position of the pump-probe measurements. The red dashed lines mark the gate voltages at which the pump-probe measurements were performed. For WS$_2$, the measurement voltage of $\SI{-5.5}{\volt}$ lies below the voltage range of the map (red arrow).}
\end{figure*}

Figure~\ref{figS2a:gatemaps} shows the gate-dependent differential reflectance of all three devices, measured with a broadband supercontinuum probe (NKT Photonics, SuperK Vera, $\SI{80}{\mega\hertz}$) covering both the $1s$ and the $2s$ resonance.
At negative voltages, only the neutral $1s$ and $2s$ resonances are observed. With increasing electron doping, the $2s$ resonance vanishes first. The $1s$ resonance then blueshifts and evolves into the repulsive polaron, transferring oscillator strength to the attractive polaron (AP) branches at lower energy \cite{sidler_fermi_2017,efimkin_many-body_2017}. In MoS$_2$, the two AP branches AP$_-^\text{s,le}$ and AP$_-^\text{s,he}$, consistent with the intra- and intervalley exciton-polaron doublet reported in Ref.~\cite{roch_spin-polarized_2019}, are not resolved due to the linewidths, but manifest as an asymmetric AP line (insets). In WS$_2$, the singlet and triplet branches AP$_-^\text{s}$ and AP$_-^\text{t}$ are observed, analogous to WSe$_2$ \cite{liu_exciton-polaron_2021}. The hole-doped regime could not be reached within the accessible gate range.

We identify the charge-neutral regime as the voltage range in which energy, linewidth and amplitude of the $1s$ and $2s$ resonances are independent of $V_\text{BG}$. Since the $2s$ exciton is particularly sensitive to free carriers (Sec.~\ref{sec:cnp_density}), the decrease of its amplitude marks the onset of electron doping. We choose the measurement voltage a few hundred millivolts below this onset, taking into account possible pump-induced doping (Sec.~\ref{sec:cnp_pump}). This results in $V_\text{BG}=\SI{-0.7}{\volt}$ for MoS$_2$ D1 and $\SI{-2.0}{\volt}$ for MoS$_2$ D2 (red dashed lines in Fig.~\ref{figS2a:gatemaps}). For WS$_2$, the first pump-probe measurement at $\SI{-4}{\volt}$, performed at the smallest detuning, showed pump-induced doping (Sec.~\ref{sec:cnp_pump}). We therefore discarded it and kept the voltage at $\SI{-5.5}{\volt}$ for the entire dataset, below the range of Fig.~\ref{figS2a:gatemaps}(c). At this voltage, the $2s$ resonance without pump is identical to the one at $\SI{-4}{\volt}$, but remains stable in the presence of the pump.

For MoS$_2$ D2, the broadband map [Fig.~\ref{figS2a:gatemaps}(b)] was recorded at a different position on the monolayer with a different gating behavior. The measurement voltage is therefore based on maps recorded with the narrowband $1s$ and $2s$ probes at the position of the pump-probe measurements [Fig.~\ref{figS2a:gatemaps}(d)].

Since the gate-dependent reflectance exhibits a small hysteresis, we always swept the gate voltage in the same sequence (from $\SI{0}{\volt}$ to negative voltages, then to positive voltages and back to $\SI{0}{\volt}$), both for the maps and when setting the measurement voltage.

\subsection{Upper bound on the residual carrier density}\label{sec:cnp_density}
The $2s$ exciton is the most sensitive indicator of free carriers in our devices. Due to its larger spatial extent and smaller binding energy, it is affected already at considerably lower densities than the $1s$ exciton \cite{liu_exciton-polaron_2021}.
\begin{figure}
\includegraphics{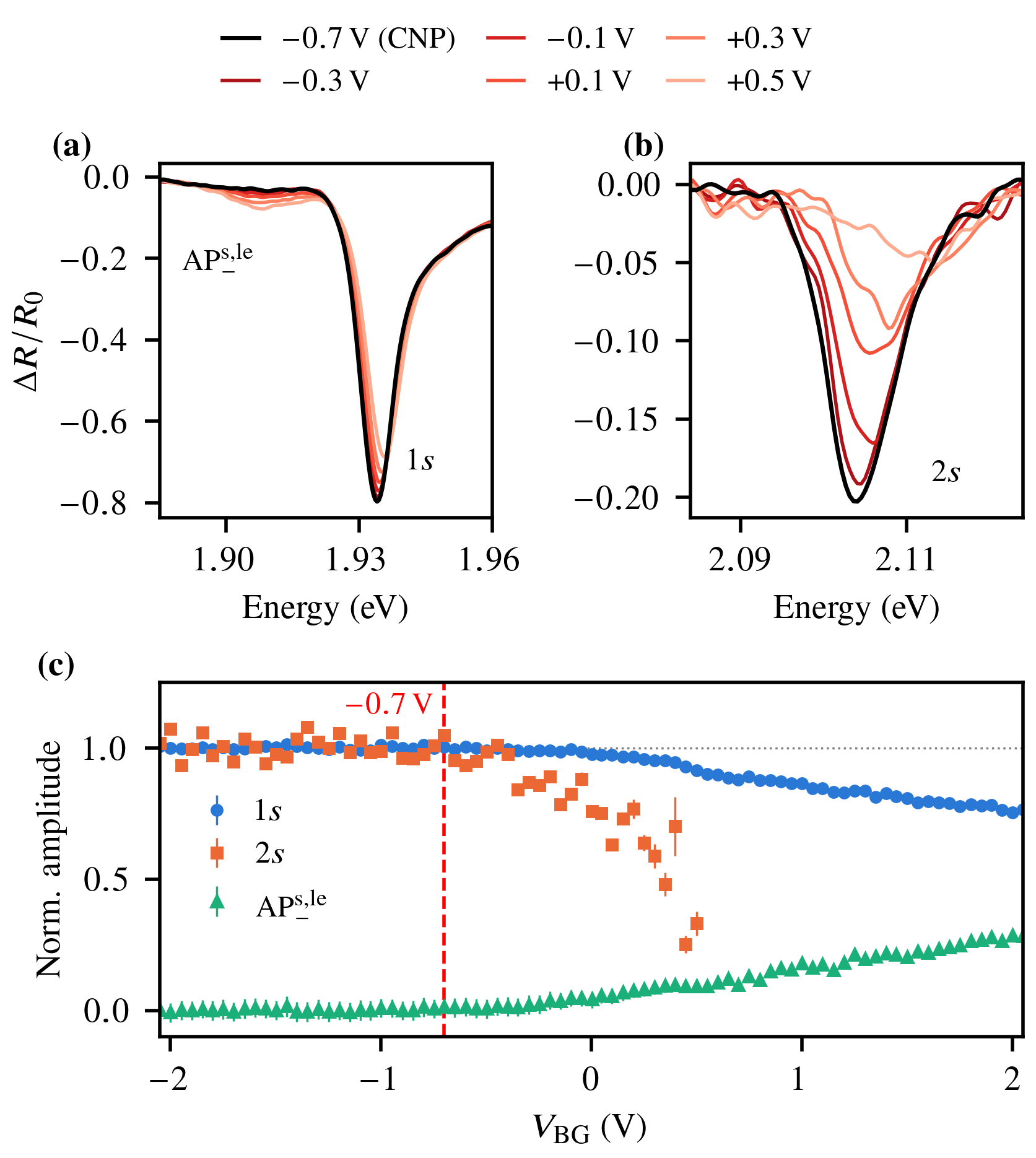}
\caption{\label{figS2b:dopingsensor} The $2s$ exciton as a sensitive probe of doping in MoS$_2$ D1. Line cuts of the gate-dependent differential reflectance at the measurement voltage ($\SI{-0.7}{\volt}$) and towards electron doping around (a) the $1s$ resonance and (b) the $2s$ resonance. In (b), the background due to the B exciton has been subtracted. (c) Fitted amplitudes of the $1s$ and $2s$ resonances as a function of $V_\text{BG}$, normalized to their mean value in the neutral regime ($\SI{-3}{\volt}<V_\text{BG}<\SI{-1}{\volt}$). The amplitude of the attractive polaron AP$_-^\text{s,le}$ is given in units of the neutral $1s$ amplitude. The red dashed line marks the measurement voltage.}
\end{figure}
Figure~\ref{figS2b:dopingsensor} shows this for MoS$_2$ D1: while the $1s$ amplitude decreases by less than $\SI{10}{\percent}$ up to $V_\text{BG}=\SI{0.5}{\volt}$, the $2s$ amplitude starts to drop at about $\SI{-0.3}{\volt}$ and is reduced to about one third at $\SI{0.5}{\volt}$. The emerging AP$_-^\text{s,le}$ is a less sensitive gauge, since it only rises clearly above the red tail of the $1s$ resonance for $V_\text{BG}\gtrsim\SI{0}{\volt}$.

To convert the gate voltage into a carrier density, we use a capacitor model with the bottom h-BN thickness (Table~\ref{tabS1:stackparams}) and the static out-of-plane dielectric constant of bulk h-BN $\varepsilon_{\perp}=3.76$ \cite{laturia_dielectric_2018}, such that $\SI{1}{\volt}$ corresponds to $\approx\SI{6.1e11}{\per\centi\meter\squared}$ in MoS$_2$ D1. The $2s$ amplitude thus decreases by about \SIrange{8}{14}{\percent} per $\SI{e11}{\per\centi\meter\squared}$ above the onset of electron doping. Taking three times its scatter in the neutral regime ($\approx\SI{4}{\percent}$, standard deviation) as the smallest detectable reduction, we obtain a rough upper bound on the residual carrier density at the measurement voltage of $|n|\lesssim\SI{2e11}{\per\centi\meter\squared}$. We observe a similar behavior for MoS$_2$ D2 and WS$_2$.

\subsection{Pump-induced doping}\label{sec:cnp_pump}
\begin{figure*}
\includegraphics{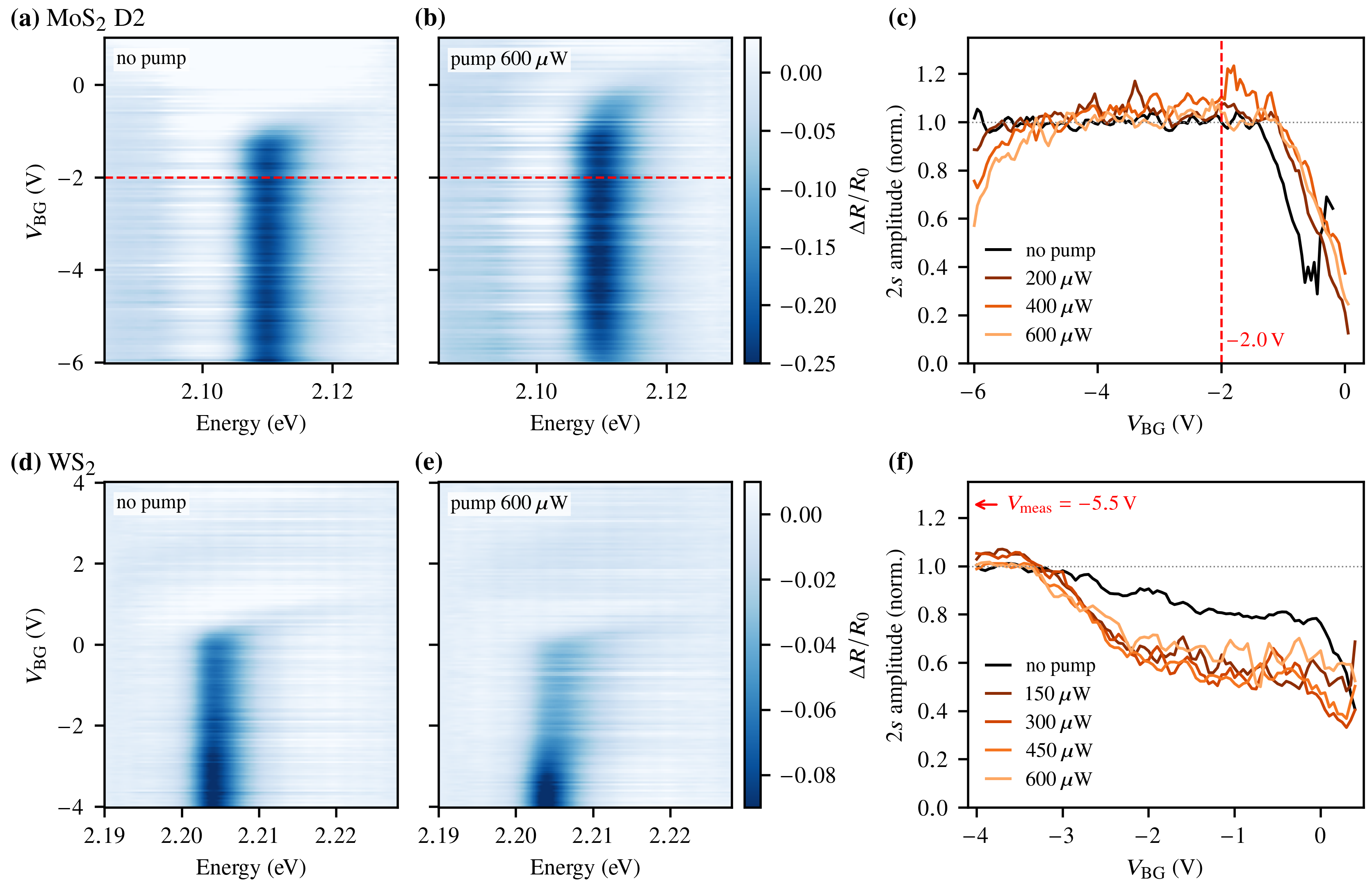}
\caption{\label{figS2c:pumpdoping} Pump-induced doping in MoS$_2$ D2 (top row) and WS$_2$ (bottom row). (a),(d) Gate-dependent differential reflectance of the $2s$ resonance without pump and (b),(e) with the pump at negative delay ($\tau=\SI{-3}{\pico\second}$, $\SI{600}{\micro\watt}$). The pump wavelengths are $\SI{660}{\nano\meter}$ ($\delta_{1s}\approx\SI{60}{\milli\electronvolt}$) for MoS$_2$ D2 and $\SI{610}{\nano\meter}$ ($\delta_{1s}\approx\SI{35}{\milli\electronvolt}$) for WS$_2$. (c),(f) Fitted $2s$ amplitude as a function of $V_\text{BG}$ for all pump powers, normalized to the measurement without pump in the neutral regime (running mean over three voltage steps). The red dashed line and the arrow mark the measurement voltages.}
\end{figure*}

Although the pump is red-detuned from the $1s$ exciton, it can change the carrier density in the monolayer. For example, carriers created by a weak residual absorption can be captured by trap states in the h-BN or at the interfaces \cite{ju_photoinduced_2014}, or photoexcited hot carriers can be injected from the illuminated graphite contact \cite{massicotte_photo-thermionic_2016}. To test for such pump-induced doping, we recorded gate-dependent maps of the $2s$ resonance with the pump at negative delay ($\tau=\SI{-3}{\pico\second}$) for several pump powers (Fig.~\ref{figS2c:pumpdoping}). At negative delay, the probe is not affected by the coherent Stark shift, but measures the steady state established by the preceding pump pulses.
In MoS$_2$ D2 [Figs.~\ref{figS2c:pumpdoping}(a)--(c)], the pump reduces the $2s$ amplitude at the most negative voltages and shifts the onset of electron doping by about $\SI{0.3}{\volt}$ to more positive voltages. Both indicate an additional positive charge. In WS$_2$ [Figs.~\ref{figS2c:pumpdoping}(d)--(f)], in contrast, the pump reduces and broadens the $2s$ resonance from about $V_\text{BG}=\SI{-3}{\volt}$ on, indicating additional electron doping. At the measurement voltages, the $2s$ resonance at negative delay agrees with the one without pump for all pump powers. For WS$_2$, this already holds below $\SI{-3.5}{\volt}$. Since the pump-induced doping became stronger at smaller detunings, we nevertheless chose a more negative measurement voltage of $\SI{-5.5}{\volt}$ (Sec.~\ref{sec:cnp_maps}). In MoS$_2$ D1, we did not observe pump-induced doping.

\subsection{Charge neutrality during the pump-probe measurements}\label{sec:cnp_negdelay}
\begin{figure*}
\includegraphics{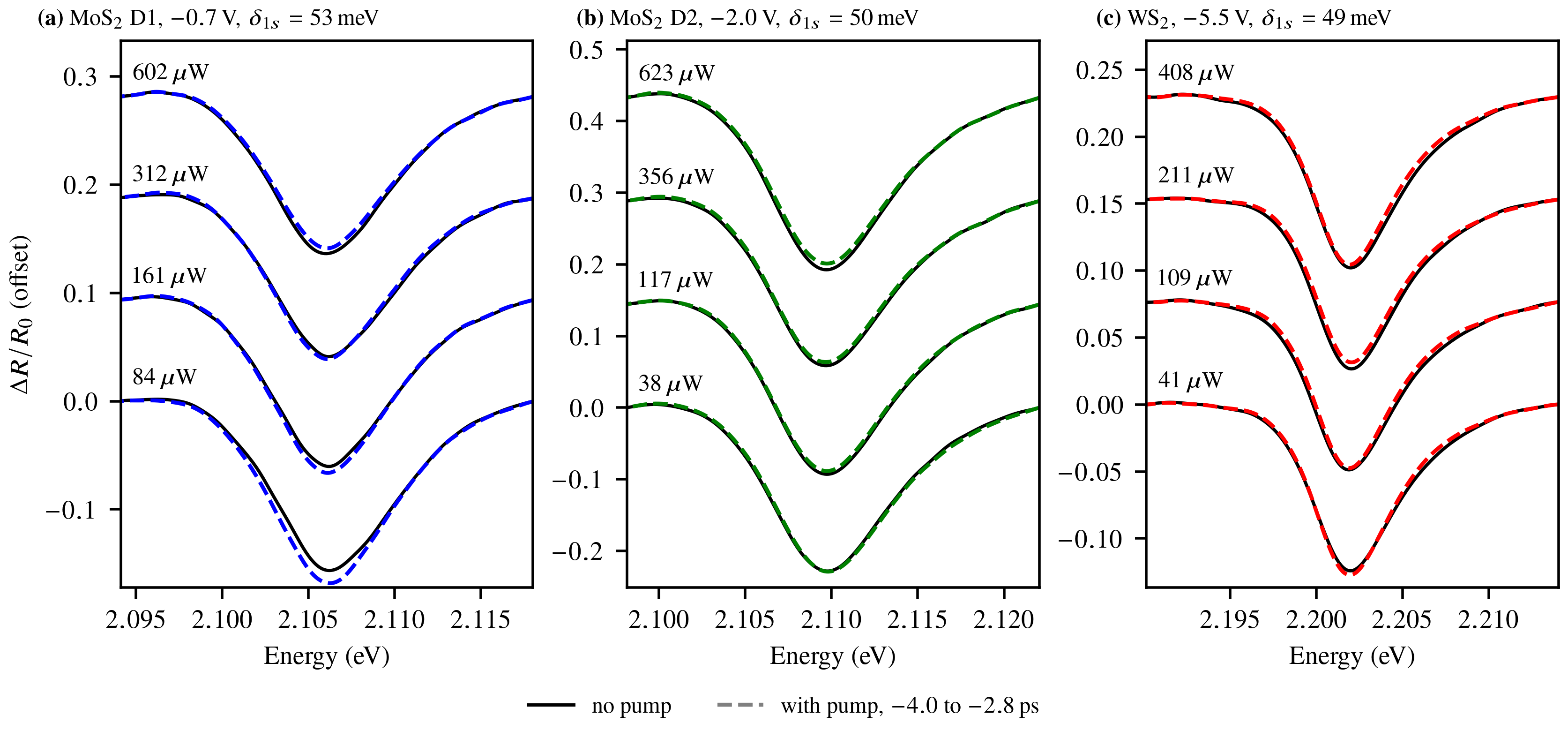}
\caption{\label{figS2d:negdelay} $2s$ reflection spectra without pump (solid) and with the pump at negative delay (dashed, mean over $\tau=\SI{-4.0}{\pico\second}$ to $\SI{-2.8}{\pico\second}$) for several pump powers at the measurement voltage and a detuning of $\delta_{1s}\approx\SI{50}{\milli\electronvolt}$ for (a) MoS$_2$ D1, (b) MoS$_2$ D2 and (c) WS$_2$. The spectra are offset vertically for clarity.}
\end{figure*}

Finally, each pump-probe measurement itself verifies the charge neutrality at the measurement voltage. First, the reflection spectrum without pump, recorded for every measurement, allows us to monitor the charge neutrality throughout the measurement series. Over all measurements, the energy of the unpumped $2s$ resonance varies by less than $\pm\SI{1}{\milli\electronvolt}$ and its amplitude by less than $\pm\SI{10}{\percent}$, without the correlated decrease in amplitude and blueshift that characterizes the onset of electron doping (Fig.~\ref{figS2b:dopingsensor}). Second, the spectra with the pump at negative delay reveal steady-state effects of the pump, such as doping or heating. Figure~\ref{figS2d:negdelay} shows an example comparing the $2s$ spectra without pump and at negative delay for several pump powers at a detuning of $\delta_{1s}\approx\SI{50}{\milli\electronvolt}$.
In all three devices, the spectra with and without pump agree well, with deviations of the resonance energy below $\SI{0.2}{\milli\electronvolt}$ and of the amplitude below $\SI{6}{\percent}$, and without a systematic dependence on the pump power. Over all pump-probe measurements, the deviations are typically on the order of $\pm\SI{0.2}{\milli\electronvolt}$ in resonance energy and $\pm\SI{10}{\percent}$ in amplitude. Since the Stark shift is extracted relative to the resonance at negative delay (see Sec.~\ref{sec:data_analysis}), such small offsets do not affect the extracted Stark shifts.

In addition, a residual doping would become apparent in the detuning dependence of the pump-probe measurements. In the presence of free carriers, the pump becomes resonant with the AP states, which lie within the investigated detuning range. In deliberately doped monolayers (not shown), the resulting real absorption leads to strong incoherent contributions, which are largest at this resonance. We do not observe such a resonant enhancement in any of the measured detuning dependencies, which further rules out a residual doping at the measurement voltages.

%%%%%%%%%%%%%%%%%%%%%%%%%%%%%%%%%%%%%%%%%%%%%%%%%%%%%%%%%%%%%%%%%%%%%%%%%%%%%
%Comparison of exciton, trion and BX binding energies
%%%%%%%%%%%%%%%%%%%%%%%%%%%%%%%%%%%%%%%%%%%%%%%%%%%%%%%%%%%%%%%%%%%%%%%%%%%%%
\section{Comparison of exciton, trion and BX binding energies}\label{sec:bx_material}
Table~\ref{tabS:bx_material} summarizes the exciton parameters of all four materials together with the measured BX and trion binding energies.
\begin{table*}
\caption{\label{tabS:bx_material} Exciton binding energies $E_B$ and rms radii $r_{1s}^\text{rms}$ of the $1s$ exciton \cite{stier_magnetooptics_2018,goryca_revealing_2019}, Bohr radii $r_{1s}^\text{B}=\sqrt{2/3}\,r_{1s}^\text{rms}$ used in Eq.~(3) of the main text, and measured BX and trion binding energies. The trion binding energies are obtained from the energies of the AP branches at low carrier density. The hole-doped AP$_+^\text{s}$ could not be measured in the WS$_2$ and MoS$_2$ devices. For MoS$_2$, the trion binding energy is determined from the low-energy intervalley exciton-polaron AP$_-^\text{s,le}$.}
\begin{ruledtabular}
\begin{tabular}{lcccc}
 & WSe$_2$ \cite{wegerhoff_coherent_2025} & WS$_2$ & MoS$_2$ D1  & MoSe$_2$ \cite{wegerhoff_coherent_2025}\\
\hline
$E_B$ (meV)  \cite{stier_magnetooptics_2018,goryca_revealing_2019} & $167$ & $180$ & $221$ & $231$\\
$r_{1s}^\text{rms}$ (nm)  \cite{stier_magnetooptics_2018,goryca_revealing_2019} & $1.7$ & $1.8$ & $1.2$ & $1.1$\\
$r_{1s}^\text{B}$ (nm) & $1.39\pm0.14$ & $1.47\pm0.15$ & $0.98\pm0.10$ & $0.90\pm0.09$\\
\vspace{-7pt}\\
$E_\text{bind}^{1s,1s}$ (meV) & $19.9\pm0.7$ & $18.6\pm0.6$ & $21.9\pm1.4$ & $29.1\pm0.6$\\
$E_\text{bind}^{2s,1s}$ (meV) & $24.2\pm1.0$ & $25.1\pm0.5$ & $29.7\pm1.0$ & $29.7\pm0.6$\\
$E_\text{bind}^{1s,1s}/E_B$ & $0.119\pm0.004$ & $0.103\pm0.003$ & $0.099\pm0.006$ & $0.126\pm0.003$\\
$E_\text{bind}^{2s,1s}/E_B$ & $0.145\pm0.006$ & $0.139\pm0.003$ & $0.134\pm0.005$ & $0.129\pm0.003$\\
\vspace{-7pt}\\
AP$_-^\text{s}$ (meV) & $35.60\pm0.08$ & $39.35\pm0.17$ & $28.61\pm0.21$ & $24.99\pm0.04$\\
AP$_-^\text{t}$ (meV) & $28.37\pm0.06$ & $28.94\pm0.11$ & n.a. & n.a.\\
AP$_+^\text{s}$ (meV) & $19.90\pm0.14$ & -- & -- & $23.10\pm0.35$
\end{tabular}
\end{ruledtabular}
\end{table*}
The trion corresponds to the zero-density limit of the attractive polaron (AP) \cite{sidler_fermi_2017,efimkin_many-body_2017}. For WS$_2$ and MoS$_2$, we therefore determine the trion binding energies from the energies of the AP branches at low electron density in the gate-dependent reflectance maps (Fig.~\ref{figS2a:gatemaps}). The hole-doped regime could not be reached in these devices. For WSe$_2$ and MoSe$_2$, we determine them in the same way from the gate-dependent reflectance measurements of Ref.~\cite{wegerhoff_coherent_2025}.

Normalized to the exciton binding energy, the $2s$-$1s$ BX binding energy in WSe$_2$, WS$_2$ and MoS$_2$ is considerably larger than the $1s$-$1s$ BX binding energy, and both decrease slightly with increasing $E_B$. In MoSe$_2$, the normalized $2s$-$1s$ binding energy follows this trend, whereas the $1s$-$1s$ binding energy is exceptionally large. MoSe$_2$ is also the only material in which the $1s$-$1s$ BX binding energy exceeds the trion binding energies.

%%%%%%%%%%%%%%%%%%%%%%%%%%%%%%%%%%%%%%%%%%%%%%%%%%%%%%%%%%%%%%%%%%%%%%%%%%%%%
%Data analysis
%%%%%%%%%%%%%%%%%%%%%%%%%%%%%%%%%%%%%%%%%%%%%%%%%%%%%%%%%%%%%%%%%%%%%%%%%%%%%
\section{Data analysis}\label{sec:data_analysis}
In the following, we discuss the data analysis used to extract the optical Stark shift from the time-resolved pump-probe measurements. In particular, we discuss how the coherent and incoherent contributions in the measured signal are distinguished.
\subsection{Fit of the delay-dependent pump-probe measurements}
To measure the optical Stark shift for a given detuning and peak intensity we perform a pump-probe measurement as shown in Figures 1(b), 2(b) and 4(a) in the main text.

First, the reflection spectrum of the exciton resonance in the absence of the pump is fitted with the function $F(E)$ with the fit parameters $A,E_0,\gamma,\theta, a, b$
\begin{align}
	F(E) &= A\left[\cos{\theta}\,L_1(E) + \sin{\theta}\,L_2(E)\right]+B(E)
\end{align}
which consists of a sum of a Lorentzian $L_1(E;E_0,\gamma)$ and a dispersive Lorentzian $L_2(E;E_0,\gamma)$ \cite{thureja_electrically_2022}, and a linear background term $B(E;a,b)$:
\begin{align}
	L_1(E;E_0,\gamma)&=\frac{\gamma/2}{(E-E_0)^2+(\gamma/2)^2}\\
	L_2(E;E_0,\gamma)&=\frac{E-E_0}{(E-E_0)^2+(\gamma/2)^2}\\
	B(E;a,b)&=a+bE \,.
\end{align}
Next, the reflection spectrum of the exciton resonance in the presence of the pump is fitted for each delay step, where $\theta, a, b$ are kept fixed from the previous fit of the reflection spectrum in the absence of the pump. 
As a result we obtain the resonance energy $E_0(\tau)$, width $\gamma(\tau)$ and amplitude $A(\tau)$ as a function of the delay $\tau$. From this, the change of the resonance energy and width as shown in Fig.\,\ref{figS4:dat_an_ws2} and Fig.\,\ref{figS5:dat_an_mos2} simply follows as:
\begin{align}
    \Delta E_0(\tau) &= E_0(\tau) - \overline{E_0(n\leq5)}\\
    \Delta \gamma(\tau) &= \gamma(\tau) - \overline{\gamma(n\leq5)}
\end{align}
where $\overline{E_0(n\leq5)}$ and $\overline{\gamma(n\leq5)}$ denotes the mean of the first five values at negative delay.

\subsection{Stark shift extraction with negligible incoherent contributions: WS$_2$ device}
\begin{figure*}
\includegraphics{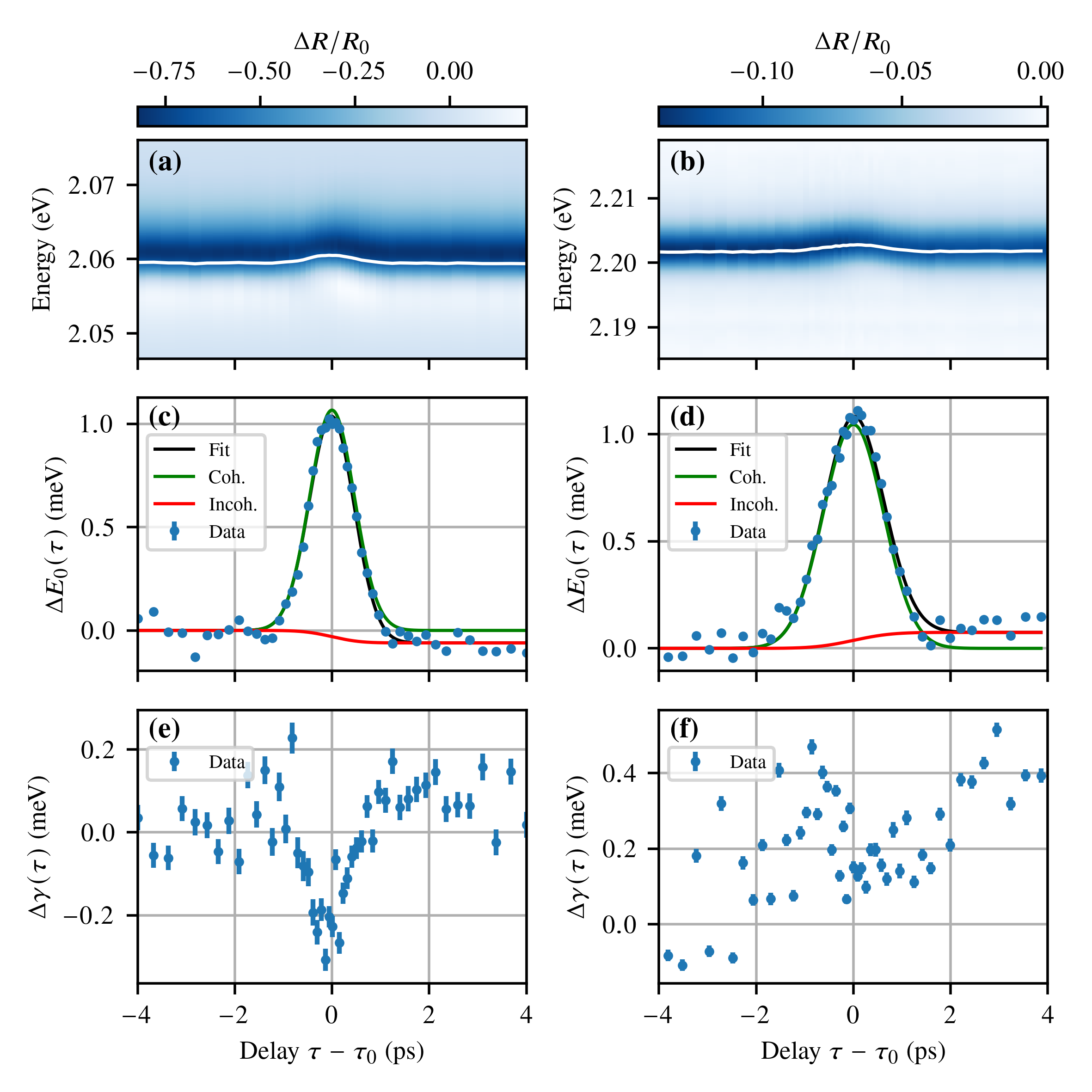}
\caption{\label{figS4:dat_an_ws2} 
Example for the Stark shift extraction in the WS$_2$ device. 
(a),(b) Differential reflection spectra of the $1s$ and $2s$ state as a function of the delay between pump and probe ($\delta_{1s}=\SI{17.4}{\milli\electronvolt}$, $I_\text{pk}^{1s} = \SI{7.9}{\mega\watt\per\centi\meter\squared}$, $I_\text{pk}^{2s} = \SI{6.5}{\mega\watt\per\centi\meter\squared}$). The white line indicates the resonance energy extracted from a fit to the differential reflection spectrum at each delay step. 
(c),(d) Change of the resonance energy $\Delta E_0(\tau)$ of the $1s$ and $2s$ state, where the black line indicates the fit consisting of the sum of the coherent (green, Eq.\,(\ref{eq:fitfunc_coh})) and incoherent (red, Eq.\,(\ref{eq:fitfunc_inc})) contribution to the energy shift as given by Eq.\,(\ref{eq:fitfunc_coh_inc}). The Stark shift $\Delta_\lambda$ is given by the amplitude of the fitted coherent contribution. 
(e),(f) Change of the resonance width $\Delta \gamma(\tau)$ of the $1s$ and $2s$ state.
}
\end{figure*}
Usually, due to the red-detuned pump, the change of the resonance energy $\Delta E_0 (\tau)$ is dominated by the coherent Stark shift and can be well described by a Gaussian function
\begin{equation}\label{eq:fitfunc_coh}
    C(\tau; A_\text{coh}, \tau_0, \sigma) = A_\text{coh} \exp{\left(-\frac{(\tau-\tau_0)^2}{2 \sigma^2}\right)}
\end{equation}
with the fit parameters $A_\text{coh}, \tau_0$ and $\sigma$. Crucially, the Stark shift is largest at zero time delay $\tau = \tau_0$ and the width $\sigma$ is governed by the temporal resolution of the pump-probe experiment.\\
However, one typically observes a small incoherent contribution to the energy shift due to a weak absorption of the pump, causing an offset between the resonance energy at positive and negative delays. 
We empirically describe this incoherent contribution by an error function
\begin{equation}\label{eq:fitfunc_inc}
    I(\tau; A_\text{inc}, \tau_0, \sigma) = \frac{A_\text{inc}}{2}\left( 1 + \text{erf}\left(\frac{\tau-\tau_0}{\sqrt{2}\sigma}\right)\right)
\end{equation}
with the fit parameters $A_\text{inc}, \tau_0$ and $\sigma$. In contrast to the coherent contribution, the incoherent contribution gradually builds up as the pump pulse is absorbed. Due to the temporal resolution of the experiment, this results in an error function with the same width $\sigma$. Here, we assume that the incoherent contribution decays slowly on the order of tens of picoseconds, such that it appears constant for the measured delay range of up to $\SI{4}{\pico\second}$.\\
The full fit function is then the sum of both terms 
\begin{align}\label{eq:fitfunc_coh_inc}
    F_{CI}(\tau; A_\text{coh}, A_\text{inc}, \tau_0, \sigma) = &C(\tau; A_\text{coh}, \tau_0, \sigma)\nonumber \\
    & + I(\tau; A_\text{inc}, \tau_0, \sigma)
\end{align}
with the fit parameters $A_\text{coh}, A_\text{inc}, \tau_0$ and $\sigma$.\\
For the WS$_2$ device this fit function describes the change of the resonance energy $\Delta E_0(\tau)$ very well [Figs.\,\ref{figS4:dat_an_ws2}(c) and \ref{figS4:dat_an_ws2}(d)], with the coherent contribution always being much larger than the incoherent contribution $A_\text{coh}\gg A_\text{inc}$. The Stark shift $\Delta_{\lambda}$ as stated in the main text is simply given by $\Delta_\lambda = A_\text{coh}$.
Furthermore, the change of the resonance width $\Delta \gamma(\tau)$ is negligible for the WS$_2$ device [Figs.\,\ref{figS4:dat_an_ws2}(e) and \ref{figS4:dat_an_ws2}(f)].

\subsection{Stark shift extraction with significant incoherent contributions: MoS$_2$ devices}
\begin{figure*}
\includegraphics{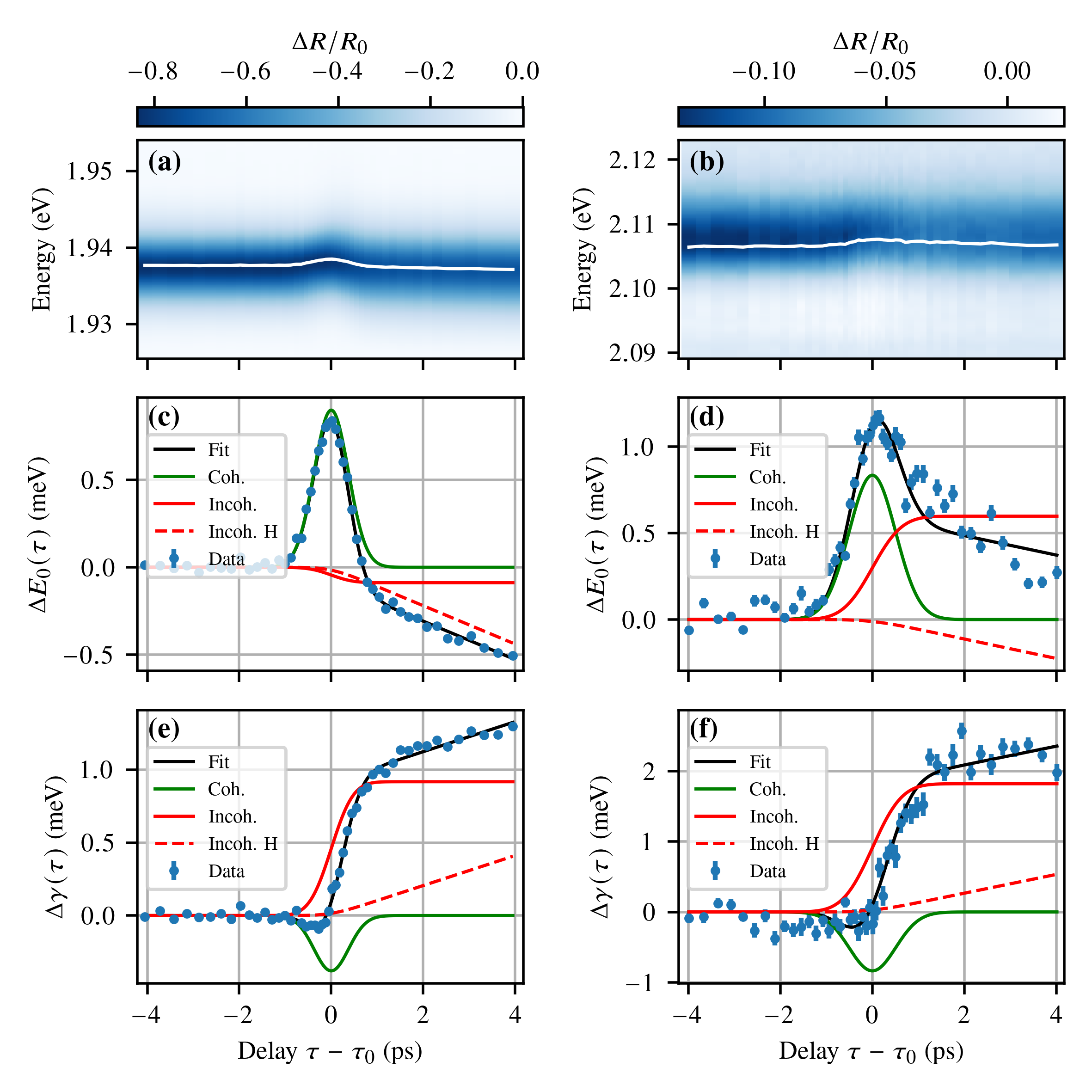}
\caption{\label{figS5:dat_an_mos2} 
Example for the Stark shift extraction in MoS$_2$ D1. 
(a),(b) Differential reflection spectra of the $1s$ and $2s$ state as a function of the delay between pump and probe ($\delta_{1s}=\SI{16.3}{\milli\electronvolt}$, $I_\text{pk}^{1s} = \SI{15.9}{\mega\watt\per\centi\meter\squared}$, $I_\text{pk}^{2s} = \SI{8.7}{\mega\watt\per\centi\meter\squared}$). The white line indicates the resonance energy extracted from a fit to the differential reflection spectrum at each delay step. 
(c),(d) Change of the resonance energy $\Delta E_0(\tau)$ of the $1s$ and $2s$ state.
(e),(f) Change of the resonance width $\Delta \gamma(\tau)$ of the $1s$ and $2s$ state.
The fit function given by Eq.\,(\ref{eq:fitfunc_coh_inc_heat_vec}) is simultaneously fitted to $\Delta E_0(\tau)$ and $\Delta \gamma(\tau)$ and indicated by the black lines in (c)-(f). Besides the coherent contribution due to the Stark shift (green, Eq.\,(\ref{eq:fitfunc_coh})) and the incoherent contribution described by an error-function (red solid, Eq.\,(\ref{eq:fitfunc_inc})), another incoherent contribution attributed to a heating process (red dashed, Eq.\,(\ref{eq:fitfunc_heat})) is considered in this model. The Stark shift $\Delta_\lambda$ is given by the amplitude of the fitted coherent contribution.
}
\end{figure*}
For both MoS$_2$ devices we observed significant incoherent contributions such that the fit function $F_{CI}$ no longer describes the resonance energy change sufficiently. Having a closer look at the change of the resonance energy and width as shown in Figures \ref{figS5:dat_an_mos2}(c)-(f), one observes a gradual redshift and broadening for positive delays. This could be explained by a heating effect where the absorbed energy is slowly transferred to the lattice, causing a linearly rising temperature. As proposed in the main text, this explanation would be compatible with the population of defect states in the MoS$_2$ ML, since such defect states primarily decay non-radiatively via multi-phonon processes \cite{li_sulfur_2017}. 
We can describe this process using a piece-wise linear function:
\begin{equation}
    h(\tau; R_\text{heat}, \tau_0) = \left[ R_\text{heat} \cdot \left(\tau - \tau_0\right) \right] \Theta\left(\tau - \tau_0\right)
\end{equation}
where $\Theta\left(\tau - \tau_0\right)$ denotes the Heaviside step function. After convoluting $h(\tau; R_\text{heat}, \tau_0)$ with a Gaussian to capture the temporal resolution of our experiment one obtains
\begin{align}\label{eq:fitfunc_heat}
    H(\tau; R_\text{heat}, \tau_0, \sigma)    = R_\text{heat} 
     &\left[\frac{\tau - \tau_0}{\sqrt{2}\sigma} 
    \left( 1+ \text{erf}\left(\frac{\tau-\tau_0}{\sqrt{2}\sigma}
    \right) \right) \right. \nonumber \\
    +&\left.\frac{1}{\sqrt{\pi}}\exp{\left(-\frac{(\tau-\tau_0)^2}{2 \sigma^2}\right)}\right]
\end{align}
with the fit parameters $R_\text{heat}, \tau_0$ and $\sigma$.
The full fit function follows as
\begin{align}
    F_{CIH}(\tau; A_\text{coh}, A_\text{inc}, R_\text{heat}, \tau_0, \sigma) = &C(\tau; A_\text{coh}, \tau_0, \sigma)\nonumber \\
    +&I(\tau; A_\text{inc}, \tau_0, \sigma) \nonumber \\
    +&H(\tau; R_\text{heat}, \tau_0, \sigma)\quad.
\end{align}
To obtain a better estimate for $\tau_0$ and $\sigma$, we simultaneously fit $F_{CIH}$ to the energy change $\Delta E_0(\tau)$ and width change $\Delta \gamma (\tau)$. Namely
\begin{align}\label{eq:fitfunc_coh_inc_heat_vec}
    &\vec{F}_{CIH}(\tau; A_\text{coh}^E, A_\text{coh}^\gamma,A_\text{incoh}^E, A_\text{incoh}^\gamma,R_\text{heat}^E, R_\text{heat}^\gamma,\tau_0, \sigma)  \nonumber \\
    &=
    \begin{pmatrix}
    F_{CIH}(\tau; A_\text{coh}^E, A_\text{inc}^E, R_\text{heat}^E, \tau_0, \sigma)\\
    F_{CIH}(\tau; A_\text{coh}^\gamma, A_\text{inc}^\gamma, R_\text{heat}^\gamma, \tau_0, \sigma)
    \end{pmatrix}
\end{align}
is fitted to the data-vector given by
\begin{equation}
    \begin{pmatrix}
    \Delta E_0(\tau)\\
    \Delta \gamma(\tau)
    \end{pmatrix}
\end{equation}
with the fit parameters $ A_\text{coh}^E$, $A_\text{coh}^\gamma$, $A_\text{incoh}^E$, $A_\text{incoh}^\gamma$, $R_\text{heat}^E$, $R_\text{heat}^\gamma$, $\tau_0$ and $\sigma$. This procedure is used for both MoS$_2$ devices for detunings up to around $\SI{50}{\milli\electronvolt}$. Above a detuning of $\SI{50}{\milli\electronvolt}$ the heating contribution becomes negligible and is omitted to avoid overfitting. Above $\SI{50}{\milli\electronvolt}$ of detuning, we are also again in the regime where the coherent contribution dominates over the incoherent contribution $A_\text{coh}^E \gg A_\text{inc}^E$.

%%%%%%%%%%%%%%%%%%%%%%%%%%%%%%%%%%%%%%%%%%%%%%%%%%%%%%%%%%%%%%%%%%%%%%%%%%%%%
%Results and Plots for MoS2 D2
%%%%%%%%%%%%%%%%%%%%%%%%%%%%%%%%%%%%%%%%%%%%%%%%%%%%%%%%%%%%%%%%%%%%%%%%%%%%%
\section{Results of second MoS$_2$ device}
As mentioned in the main text, the large incoherent contributions observed in MoS$_2$ D1 motivated the fabrication of a second device MoS$_2$ D2 to rule out the possibility that these contributions are device-specific effects. In this section we show and compare the results extracted from D2 with those of D1 given in the main text.

%Co-circular results
\subsection{Co-circular configuration}
\begin{figure}
\includegraphics{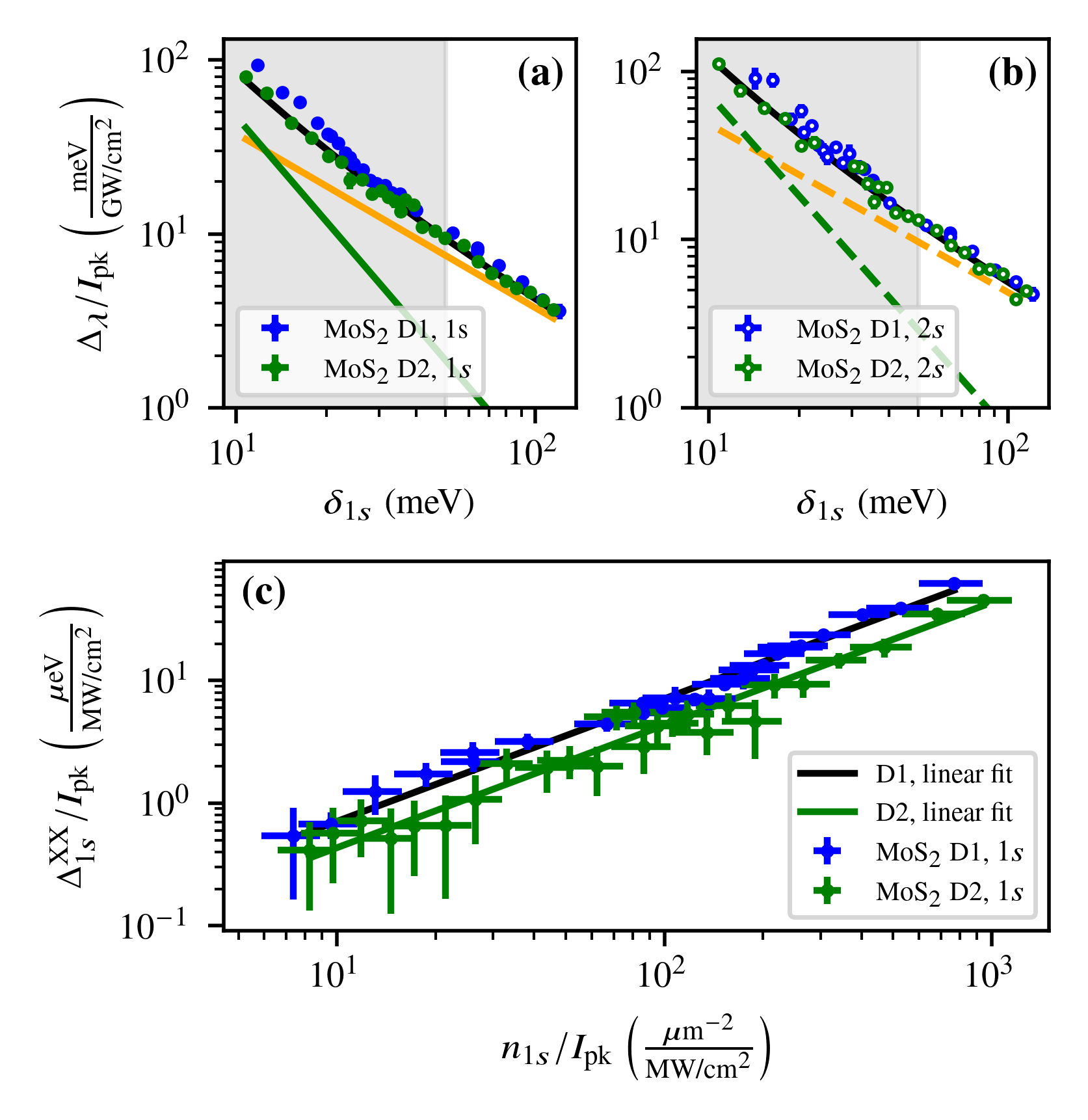}
\caption{\label{figS6:cocirc_D1D2comp} 
Co-circular detuning dependence and $1s$-$1s$ interaction strength determination for MoS$_2$ D2 and comparison with MoS$_2$ D1.
(a)-(b) Detuning dependence of the $1s$ (filled symbols) and $2s$ Stark shift (open symbols) in MoS$_2$ D2 (green) and MoS$_2$ D1 (blue). The gray region marks the range of detunings where we observe significant incoherent contributions and use Eq.\,(\ref{eq:fitfunc_coh_inc_heat_vec}) for the extraction of the Stark shift.
In (a)-(b) the black curve is the fit consisting of the sum of XP (orange) and XX (green) contribution as given in Eq.\,(1) in the main text to the Stark shift strength of MoS$_2$ D2. The XP contribution is subtracted from the data points to determine the $1s$-$1s$ interaction strength in (c), where the detuning is converted to a virtual $1s$ exciton density normalized to the peak intensity $n_{1s}/I_\text{pk}$. The $1s$-$1s$ interaction strength follows from the slope of a linear fit.}
\end{figure}

The detuning dependence for the $1s$ and $2s$ state is shown in Figures \ref{figS6:cocirc_D1D2comp}(a) and \ref{figS6:cocirc_D1D2comp}(b). 
For detunings above $\SI{30}{\milli\electronvolt}$, the normalized Stark shifts $\Delta_\lambda / I_\text{pk}$ of both devices agree within about $\SI{10}{\percent}$. Such an agreement in absolute values is not guaranteed between devices, since it requires the exact determination of the peak intensity reaching the monolayer, which for example depends on the exact knowledge of the layer thicknesses. A major advantage of our method is that the determination of interaction strengths and ratios is insensitive to such a global pre-factor in the peak intensity. To compare the detuning dependencies of the two devices, one must therefore examine whether the data points run parallel to one another in the double-logarithmic plots [Figs.\,\ref{figS6:cocirc_D1D2comp}(a) and \ref{figS6:cocirc_D1D2comp}(b)]. 
Doing so one observes that the data points for D2 bend downwards compared to D1 for detunings smaller than $\SI{30}{\milli\electronvolt}$, where they lie up to about $\SI{25}{\percent}$ below those of D1. As a result, the extracted $1s$-$1s$ interaction strength indicated by the green line in Figure \ref{figS6:cocirc_D1D2comp}(c) is smaller than the one in D1.
Meanwhile, the $2s$-$1s$ to $1s$-$1s$ interaction strength ratio $U_{2s1s}/U_{1s1s}$, as well as the photonic enhancement ratio $a_{2s1s}/a_{1s1s}$ agree with the one of D1 as given in  Table \ref{tabS3:cocirc_ratios_D1D2comp}.
\begin{table}
\caption{\label{tabS3:cocirc_ratios_D1D2comp} 
Comparison of the $1s$-$1s$ interaction strength $U_{1s1s}$, the $2s$-$1s$ to $1s$-$1s$ interaction strength ratio $U_{2s1s}/U_{1s1s}$ and the photonic enhancement ratio $a_{2s1s}/a_{1s1s}$ between MoS$_2$ D1 and D2.}
\begin{ruledtabular}
\begin{tabular}{lccc}
& MoS$_2$ D1& MoS$_2$ D2& Mean \\
\hline
$U_{1s1s}$ ($\si{\micro\electronvolt\micro\meter\squared}$) &$0.071\pm0.015$ &$0.043\pm0.009$ & $0.051\pm0.008$\\ 
\vspace{-7pt}\\
$U_{2s1s}/U_{1s1s}$ & $1.32\pm0.15$ & $1.54\pm0.21$ & $1.39\pm0.12$\\
\vspace{-7pt}\\
$a_{2s1s}/a_{1s1s}$  & $1.33\pm0.08$ & $1.29\pm0.08$ &  $1.31\pm0.05$\\
\end{tabular}
\end{ruledtabular}
\end{table}

%Cross-circular results
\subsection{Cross-circular configuration}
\begin{figure}
\includegraphics{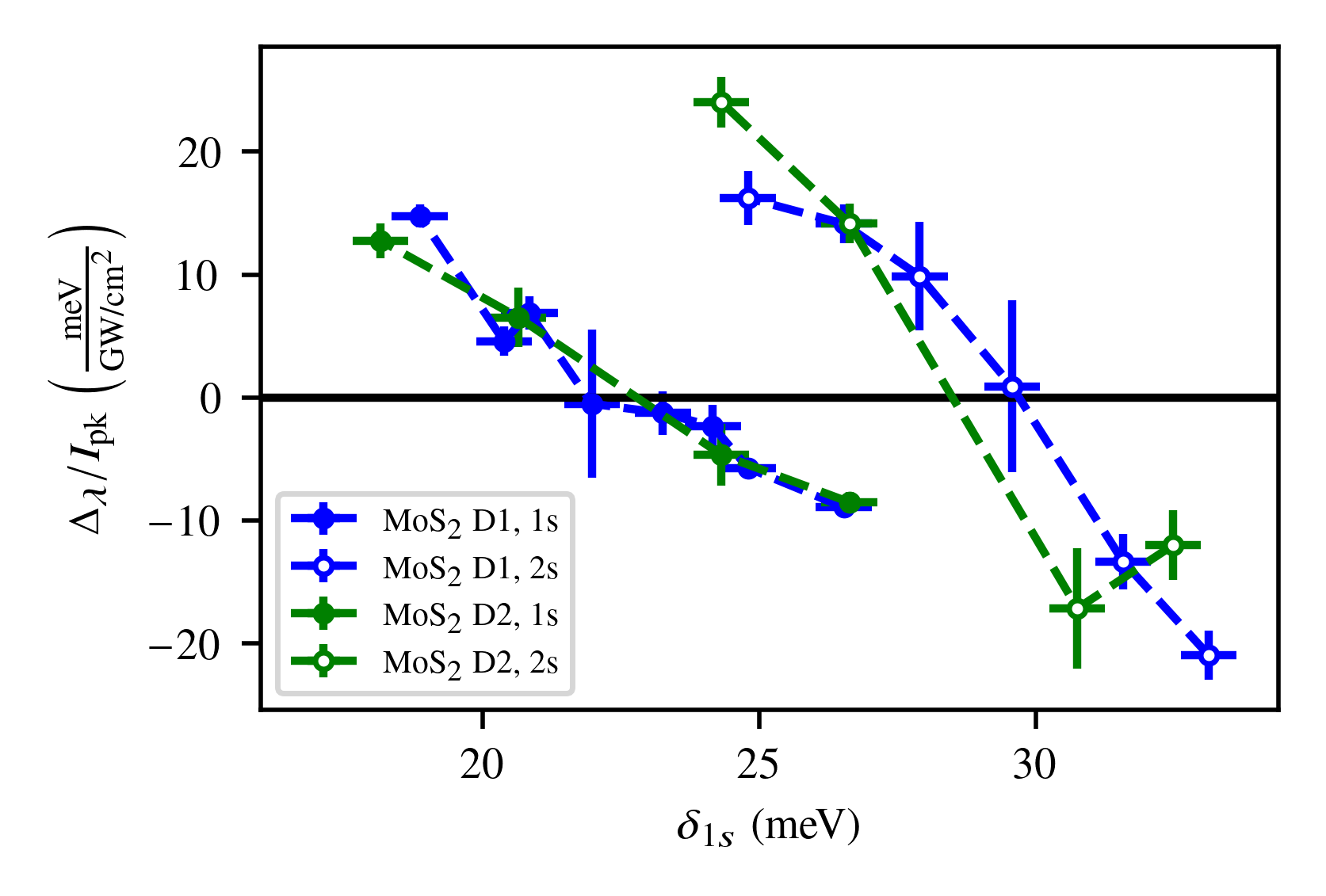}
\caption{\label{figS7:crosscirc_D1D2comp} 
Comparison of the cross-circular detuning dependence in MoS$_2$ D2 (green) and MoS$_2$ D1 (blue).
}
\end{figure}

Comparing the cross-circular detuning dependence of MoS$_2$ D1 and D2 we observe an excellent agreement between both devices [Fig.\,\ref{figS7:crosscirc_D1D2comp}]. However, the biexcitonic sign-change was mapped out with finer steps in the detuning for MoS$_2$ D1. Therefore the value extracted from MoS$_2$ D1 is stated in Table I of the main text.

%%%%%%%%%%%%%%%%%%%%%%%%%%%%%%%%%%%%%%%%%%%%%%%%%%%%%%%%%%%%%%%%%%%%%
% Incoherent contribution and PLE measurement
%%%%%%%%%%%%%%%%%%%%%%%%%%%%%%%%%%%%%%%%%%%%%%%%%%%%%%%%%%%%%%%%%%%%%
\section{Intensity- and detuning-dependence of incoherent contribution}\label{ap:incoh}
In the following we analyze the intensity and detuning dependence of the observed incoherent contributions in the Stark shift measurements on the MoS$_2$ devices. To this end, we examine the heating rates and compare the results to those of photoluminescence excitation spectroscopy (PLE).
\subsection{Heating rate observed in Stark shift measurements}
\begin{figure}
\includegraphics{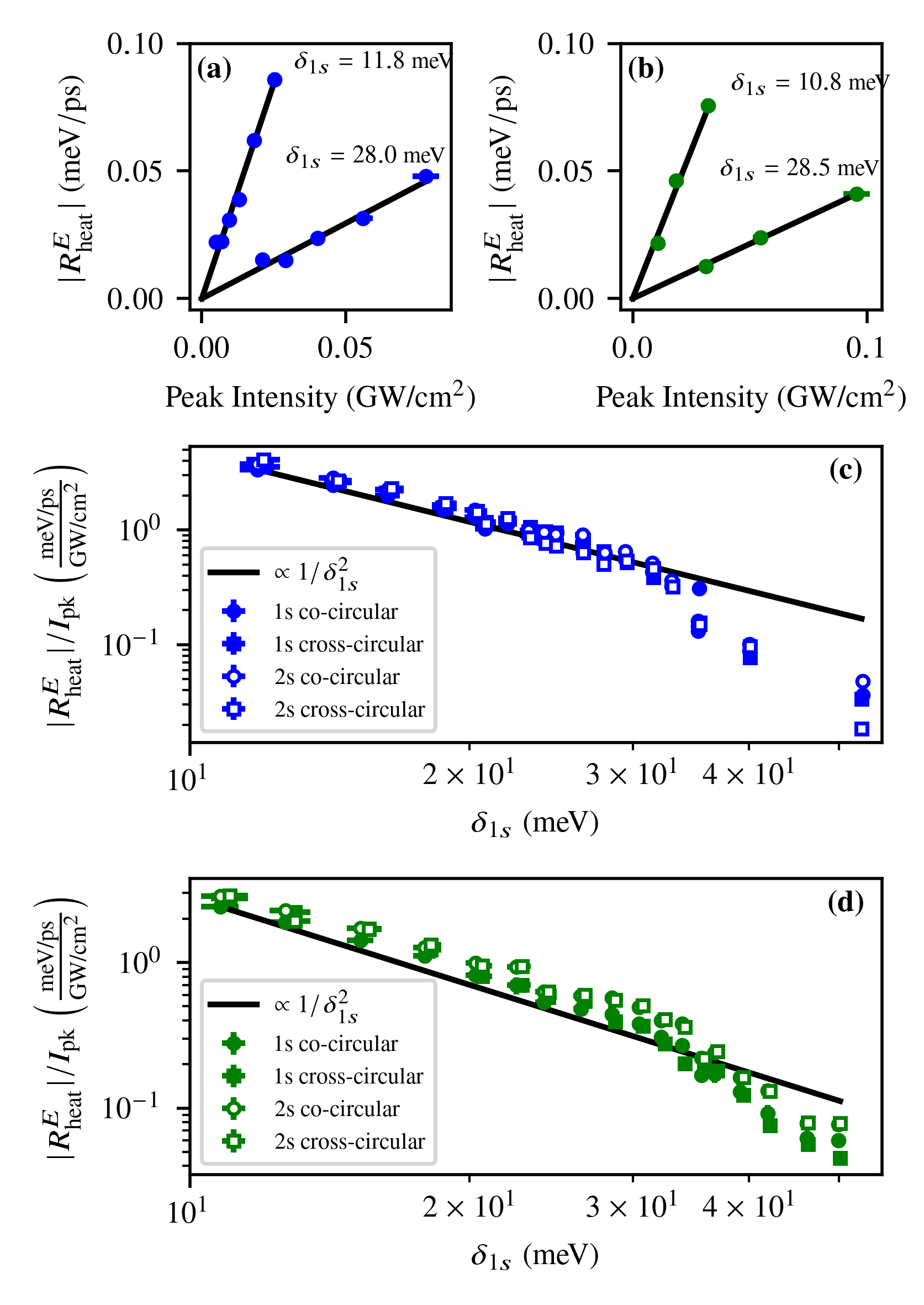}
\caption{\label{figS8:heatrate} 
Dependence of the absolute heating rate $\vert R_\text{heat}^E \vert$ on peak intensity and detuning. The linear dependence of the heating rate with the peak intensity is shown for the $1s$ state in co-circular configuration and two exemplary detunings for (a) MoS$_2$ D1 and (b) MoS$_2$ D2. The black curve indicates a linear fit from which the normalized heating rate $\vert R_\text{heat}^E \vert/ I_\text{pk}$ is determined. The detuning dependence of $\vert R_\text{heat}^E \vert / I_\text{pk}$ is shown in (c) for MoS$_2$ D1 and (d) for MoS$_2$ D2.
}
\end{figure}
When the ML is heated up, this causes a redshift of the resonance energy. The rate of this redshift is described by the fit-parameter $R_\text{heat}^E$ and determines the slope of the red dashed line in Figures \ref{figS5:dat_an_mos2}(c) and \ref{figS5:dat_an_mos2}(d). Accordingly, $R_\text{heat}^E$ must always be a negative quantity. In the following we work with the absolute heating rate $\vert R_\text{heat}^E \vert$.
To verify whether our interpretation of the gradual redshift being caused by heating is plausible, the following statements about the absolute heating rate $\vert R_\text{heat}^E \vert$  must be true:
\begin{enumerate}
    \item The rate should linearly increase with the peak intensity of the pump pulse.
    \item The rates should be the same for co-circular and cross-circular measurements.
    \item The rates should be the same for $1s$ and $2s$ measurements, since the redshift due to a temperature increase is dominated by a change of the bandgap energy, which affects the transition energy of the $1s$ and $2s$ state in the same manner \cite{arora_excitonmose2_2015, golyshkov_excited_2024}.
\end{enumerate}

First of all, the absolute heat rate does indeed increase linearly with the peak intensity as shown for a few examples in Figures \ref{figS8:heatrate}(a) and \ref{figS8:heatrate}(b). This is true for both devices, all detunings, both states and both polarization configurations. Due to the linear scaling with the peak intensity we can from now on specify the heating rate normalized to the peak intensity $\vert R_\text{heat}^E \vert / I_\text{pk}$. Looking at the detuning dependence of the normalized heating rate shown in Figures \ref{figS8:heatrate}(c) and \ref{figS8:heatrate}(d) we can also confirm, that the heating rate is, apart from small fluctuations, the same for both polarizations and both exciton states. Furthermore, the normalized heating rate decreases with increasing detuning $\delta_{1s}$ of the pump and roughly follows a $1/\delta_{1s}^2$ dependence.

\subsection{Photoluminescence excitation spectroscopy}
\begin{figure}
\includegraphics{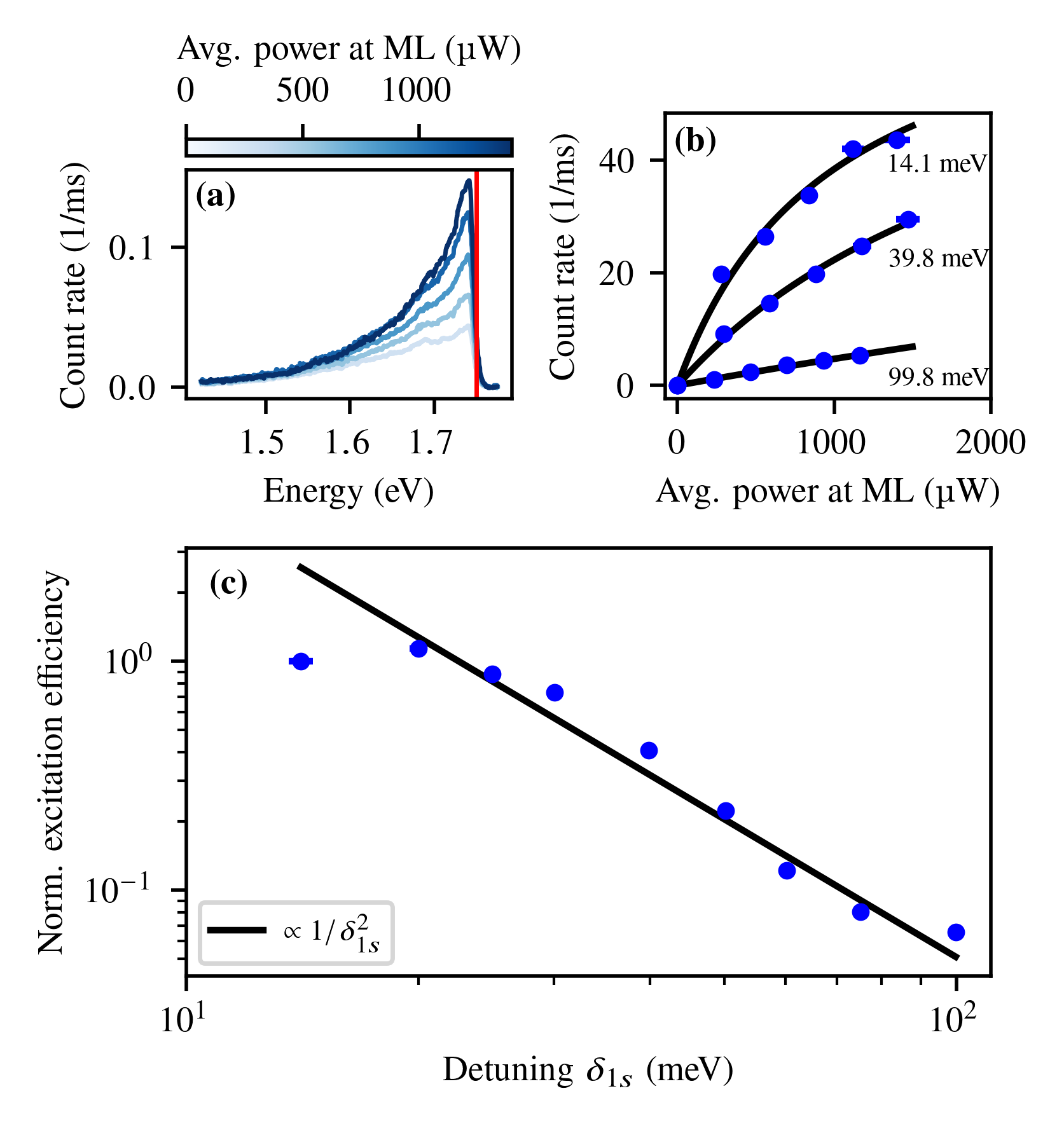}
\caption{\label{figS9:ple} 
Photoluminescence excitation spectroscopy carried out on MoS$_2$ D1. (a) PL spectra measured at a pump detuning of $\delta_{1s} = \SI{14.1}{\milli\electronvolt}$. The cut-off due to the bandpass filter used here is indicated by the red line. The PL spectra are then integrated and plotted as a function of excitation power in (b) for three exemplary detunings. The black curves in (b) are a fit using Eq.\,(\ref{eq:sat}), from which the saturation power $P_\text{sat}$ is determined. The normalized excitation efficiency, which scales inversely with the saturation power, is shown in (c) as a function of the detuning.
}
\end{figure}
As discussed in the main text, we observe broadband PL emission red-detuned from the neutral exciton, which we attribute to sulfur defects in the MoS$_2$ ML (see Figure 4(c) in the main text). To compare the detuning dependence of the incoherent contributions with the excitation efficiency of these defect states, we employ the same excitation conditions as in the Stark shift pump-probe measurements. Specifically, the ultrafast pump pulse is red-detuned by $\delta_{1s}$ from the $1s$ exciton, and the resulting defect PL is recorded between $\SI{1.42}{\electronvolt}$ and $\SI{1.75}{\electronvolt}$, corresponding to a detuning of $\SI{0.52}{\electronvolt}$ to $\SI{0.19}{\electronvolt}$, using a bandpass filter. The PL spectrum is measured for different excitation powers [Fig.\,\ref{figS9:ple}(a)] and exhibits a saturation behavior that changes as a function of the pump detuning  [Fig.\,\ref{figS9:ple}(b)]. 

This saturation behavior is measured for  detunings between $\SI{14}{\milli\electronvolt}$ and $\SI{100}{\milli\electronvolt}$ and fitted with a function of the form
\begin{equation}\label{eq:sat}
I(P) = I_\text{sat} \frac{P}{P+P_\text{sat}}
\end{equation}
where $I_\text{sat}$ describes the maximum PL intensity  and $P_\text{sat}$ the saturation power at which half of $I_\text{sat}$ is reached. This function is fitted to all saturation curves with one common fit parameter $I_\text{sat}$ and a separate fit parameter $P_\text{sat}$ for each detuning. The excitation efficiency $\eta$, which scales inversely with the saturation power $\eta\propto1/P_\text{sat}$, is shown in Figure \ref{figS9:ple}(c) and follows a $1/\delta_{1s}^2$ detuning dependence. The incoherent heating rate shown in Figures \ref{figS8:heatrate}(c) and \ref{figS8:heatrate}(d) also roughly follows a $1/\delta_{1s}^2$ detuning dependence. This similarity in detuning dependence suggests that the incoherent heating originates from the same excitation process as the PLE signal.

Finally, we note, that the necessary power to drive the PL into saturation for a given detuning is much larger than the maximum power used in the Stark shift measurement that also causes the heating. Considering the detuning of around $\SI{14}{\milli\electronvolt}$ shown in Figure \ref{figS9:ple}(b) the saturation power is approximately $\SI{1000}{\micro\watt}$ corresponding to a peak intensity of around  $\SI{0.2}{\giga\watt\per\square\centi\meter}$ which is ten times larger than the maximum peak intensity used in the Stark shift measurements at this detuning (see for example Figure \ref{figS8:heatrate}(a)). Accordingly, there is no contradiction between the linear power scaling of the heating rate and the saturation observed in PLE.

\end{document}